\documentclass[a4paper,11pt]{article}

\pdfoutput=1
\usepackage{jheppub}
\usepackage{subcaption}
\usepackage{mathtools}
\usepackage{physics}
\usepackage{bm}
\usepackage{bbm}
\usepackage{slashed}
\usepackage{cancel}
\usepackage{dcolumn}
\usepackage{float}
\usepackage[title]{appendix}
\usepackage[normalem]{ulem}
\usepackage{comment}
\usepackage{xcolor}
\usepackage{amsmath}
\usepackage[numbers,sort&compress]{natbib}
\usepackage{tikz}
\usepackage{tikz-3dplot}
\usetikzlibrary{
  arrows.meta,
  patterns,
  positioning,
  shapes.geometric,
  decorations.pathreplacing
}

\definecolor{codegreen}{rgb}{0,0.6,0}
\definecolor{codegray}{rgb}{0.5,0.5,0.5}
\definecolor{codepurple}{rgb}{0.58,0,0.82}
\definecolor{backcolour}{rgb}{0.95,0.95,0.92}

\begin{document}

\title{Chiral instability and self-similar inverse transfer in an axion-photon-fermion system}
\author[a,b,c]{Kohei Kamada}
\author[a,d,e]{and Wen Zhong}

\affiliation[a]{School of Fundamental Physics and Mathematical Sciences, Hangzhou Institute for Advanced Study, University of Chinese Academy of Sciences (HIAS-UCAS), 310024 Hangzhou, China}
\affiliation[b]{International Centre for Theoretical Physics Asia-Pacific (ICTP-AP), Hangzhou/Beijing, China}
\affiliation[c]{Research Center for the Early Universe, The University of Tokyo, Bunkyo-ku, Tokyo 113-0033, Japan}
\affiliation[d]{Institute of Theoretical Physics, Chinese Academy of Sciences, Beijing 100190, China}
\affiliation[e]{University of Chinese Academy of Sciences, Beijing 100049, China}

\emailAdd{kohei.kamada@ucas.ac.cn}
\emailAdd{zhongwen24@mails.ucas.ac.cn}
\abstract{
In axion electromagnetism with chiral fermions, 
axions couple to electromagnetic fields through the Chern-Simons term, while chiral fermions affect their evolution through
the chiral magnetic effect. 
Neglecting the plasma velocity, we analytically and numerically investigate the real-time evolution of this coupled system by solving the axion-Maxwell-Chern-Simons equations starting from a homogeneous axion background with a nonvanishing initial velocity. 
We find that the chiral instability leads to the exponential amplification of the magnetic helicity and fermion chiral asymmetry until they reach
their respective equilibrium values, which can be analytically determined. 
This is followed at late times by a self-similar inverse transfer of the magnetic fields to larger scales 
with approximately conserved magnetic helicity, characterized by analytically predictable scaling exponents. 
We also examine cosmological applications of this dynamics with the axiogenesis scenario in mind. 
We find that the self-similar inverse transfer persists even when the magnetic helicity decreases following the cosmological evolution of the axion velocity.
}

\maketitle
\section{Introduction} 

Axions and axion-like particles (axions, in short) are pseudoscalar fields
that may appear as (pseudo) Nambu-Goldstone bosons of spontaneously broken global symmetries~\cite{Peccei:1977hh,Weinberg:1977ma,Wilczek:1977pj,Marsh:2015xka} or arise from superstring 
theory compactifications~\cite{Svrcek:2006yi,Arvanitaki:2009fg}. 
They can also emerge as quasi-particle excitations in topological materials~\cite{Wilczek:1987mv,Qi:2008ew,Qiu:2025bbi}. 
One of their characteristic features is that they generally have a topological coupling to gauge fields. 
Such couplings modify Maxwell's equations, 
giving rise to a rich variety of phenomena. 
These include axion-photon conversion in external magnetic fields~\cite{Sikivie:1983ip,Raffelt:1987im}, cosmic birefringence~\cite{Carroll:1989vb,Lue:1998mq,Fujita:2020ecn}, 
and an axion-induced current that leads to 
gauge field production during axion inflation~\cite{Turner:1987bw,Garretson:1992vt,Anber:2006xt}, 
and dark photon production from dynamical axion backgrounds in the post-inflationary Universe~\cite{Choi:2016kke,Agrawal:2017eqm,Kitajima:2017peg}. 
In condensed matter systems, axion electrodynamics also gives rise to 
intriguing phenomena such as axion polaritons~\cite{2010NatPh...6..284L,Qiu:2025bbi} 
and electric-field-induced instabilities~\cite{Ooguri:2011aa,Yamamoto:2023uzq}. 

While the Chern-Simons coupling of the axions to gauge fields can  originate from the chiral anomaly~\cite{Adler:1969gk,Bell:1969ts}, the anomaly can also manifest itself more directly in the interplay between the gauge fields and fermions. 
Namely, in a plasma with a chiral imbalance of fermions, an electric current parallel to the magnetic field is induced, a phenomenon known as the chiral magnetic effect (CME)~\cite{Vilenkin:1980fu,1998PhRvL..81.3503A,Fukushima:2008xe}.
Similarly to the axion-induced current, 
the CME leads to the instability of helical gauge fields, known as the  
chiral plasma instability (CPI)~\cite{Joyce:1997uy,Akamatsu:2013pjd}. 
It has been found that amplified helical magnetic fields undergo a self-similar inverse transfer to larger scales~\cite{Boyarsky:2011uy,Hirono:2015rla,Schober:2017cdw,Masada:2018swb}, 
which can be understood in terms of the conservation of a linear combination of fermion chirality and magnetic helicity.\footnote{A self-similar inverse transfer has also been found in the case 
of electric-field-induced instabilities as a consequence of the conservation of the conserved charge associated with one-form symmetry~\cite{Hirono:2025dhz}.}
Although fermion mass terms or Yukawa interactions explicitly break chiral symmetry and tend to erase the chiral imbalance, the associated relaxation timescale can be much longer than the characteristic timescale of the CPI~\cite{Campbell:1992jd,Domcke:2020kcp,Domcke:2020quw}. 
Such chiral phenomena can occur and have important consequences in astrophysics and cosmology (see Ref.~\cite{Kamada:2022Chiral} for a review). 

Since chiral fermions are ubiquitous in realistic physical systems, 
it is natural to extend axion electromagnetism to incorporate the CME, 
in which case the interplay between the axion dynamics, helical magnetic fields, and fermion asymmetries can significantly affect the evolution of the system. 
One particularly interesting example is a rolling axion in the early Universe well before electroweak symmetry breaking, when certain fermion chiralities are approximately conserved up to the effects of the chiral anomaly.
In such a case, a rolling axion induces an instability of helical magnetic fields, 
whose amplification is accompanied by the generation of fermion chirality~\cite{Domcke:2018eki}. 
Note that axion motion can also act as an effective chemical potential for fermions~\cite{Cohen:1987vi,Co:2020jtv,Domcke:2020kcp}. 
In the absence of the chiral fermions, the instability 
would persist until the axion velocity is sufficiently reduced by the backreaction of the amplified magnetic fields.
In the presence of chiral fermions, on the other hand, the instability is expected to terminate when the current induced by the CME compensates for the axion-induced current, even if the axion velocity remains nearly unchanged.
Similarly to the case of the CPI, one may expect a self-similar inverse transfer of magnetic fields to follow the saturation of the instability.

Such a situation has been considered 
in Ref.~\cite{Co:2022kul} 
in the context of axiogenesis~\cite{Co:2019wyp} and kinetic misalignment~\cite{Co:2019jts}, 
where the phase of a complex scalar plays the role of the axion 
and acquires an initial velocity through an Affleck-Dine-like mechanism~\cite{Affleck:1984fy,Dine:1995kz}. 
In Ref.~\cite{Co:2022kul}, the amount of magnetic helicity generated by the instability was estimated on the basis of the conservation laws involving the Peccei–Quinn charge, fermion chirality, and magnetic helicity, together with the minimization of the free energy.
It was further argued that the amplified helical magnetic fields of the Standard Model hypercharge U(1)$_Y$ gauge field undergo an inverse cascade  to larger scales and contribute to the baryon asymmetry of the Universe through the decay of hypermagnetic helicity during the electroweak crossover~\cite{Giovannini:1997eg,Giovannini:1997gp,Fujita:2016igl,Kamada:2016eeb,Kamada:2016cnb}. 
However, how the system dynamically approaches the quasi-equilibrium state and how the amplified magnetic fields subsequently evolve in the presence of both a rolling axion and chiral fermions remain to be clarified.

In this paper, we investigate the real-time dynamics of this coupled axion–photon–fermion system both analytically and numerically, with particular attention to the saturation of the instability and the subsequent self-similar evolution of the magnetic fields.
To elucidate the essential features of the dynamics relevant to the Standard Model of particle physics, we consider a simple model with SU(2) $\times$ U(1) gauge symmetry, massless chiral fermions, 
and an axion with a negligible potential and a nonzero initial velocity, taking into account both the Abelian chiral anomaly and the non-Abelian sphaleron processes~\cite{Manton:1983nd,Klinkhamer:1984di,Kuzmin:1985mm}.
We neglect the plasma velocity field and spatial dependence of the axion field throughout this study to isolate the effects of the axion dynamics and the CME on the evolution of the magnetic fields.
We first study the system in flat spacetime and show that the chiral instability leads to the amplification of magnetic helicity and fermion asymmetries until they reach their respective equilibrium values. We also show that the magnetic fields subsequently undergo a self-similar inverse transfer with approximately conserved magnetic helicity, similarly to the case without an axion background studied in Ref.~\cite{Hirono:2015rla}.

We then extend our study to an expanding Universe with the 
axiogenesis scenario in mind.
In particular, we investigate how the evolution of the magnetic fields and fermion asymmetries is affected by the time dependence of the axion velocity due to cosmic expansion. 
This is particularly relevant to baryogenesis from the decay of helical hypermagnetic fields.
We find that as the axion velocity decreases due to cosmic expansion, the magnetic helicity tracks its decreasing instantaneous equilibrium value, provided that the magnetic helicity can relax toward its instantaneous equilibrium value sufficiently rapidly.
Interestingly, the self-similar inverse transfer persists even though the comoving magnetic helicity is no longer conserved. 
Once this condition is no longer satisfied, the magnetic helicity and some of the fermion asymmetries decay rapidly. 
Our results highlight the potentially important role of the subsequent evolution of the axion field in determining the fate of the magnetic helicity generated by the instability.

The rest of this paper is organized as follows. 
In Sec.~\ref{sec:model}, we introduce our model and derive the evolution equations and conservation laws of the system. 
In Sec.~\ref{sec:AnalyticEstimates}, we analytically investigate the evolution of the system, followed by a numerical study in Sec.~\ref{sec:NumericalStudy}. 
In Sec.~\ref{sec:Cosmology}, we discuss cosmological applications of our results. 
Section~\ref{sec:Discussion} is devoted to discussion and conclusions.

\section{Coupled axion--photon--fermion system} \label{sec:model}

\subsection{Model of the system and evolution equations} 

To investigate the coupled evolution of an axion field, magnetic fields, and fermion asymmetries, we consider a toy model with an  SU(2) $\times$ U(1) gauge symmetry
and two sets of massless leptons. The Lagrangian is given by 
\begin{align}
\mathcal{L}= & \frac{1}{2}\left(\partial_\mu \phi\right)^2-V_\phi(\phi)-\frac{1}{4} F_{\mu \nu} F^{\mu \nu}-\frac{1}{2} \operatorname{Tr}\left[W_{\mu \nu} W^{\mu \nu}\right] \notag \\
& +\mathrm{i}\sum_{i=1,2}\left(L^{\dagger}_i \bar{\sigma}^\mu D_\mu L_i+e_{Ri}^{\dagger} \sigma^\mu D_\mu e_{Ri}\right) \notag \\
& +c_A \frac{\alpha_1}{4 \pi f_a} \phi F_{\mu \nu} \tilde{F}^{\mu \nu}+c_W \frac{\alpha_2}{4 \pi f_a} \phi \operatorname{Tr}\left[W_{\mu \nu} \tilde{W}^{\mu \nu}\right] , 
\end{align}
where $\phi$ denotes the axion-like particle
and $V(\phi)$ is its potential. 
The field strength tensors of the U(1) and SU(2) gauge fields are defined as
$F_{\mu\nu} = \partial_\mu A_\nu - \partial_\nu A_\mu$ and $W_{\mu\nu} = W_{\mu\nu}^a T^a$ with 
$W_{\mu\nu}^a = \partial_\mu W_\nu^a - \partial_\nu W_\mu^a + g_2 f^{abc} W_\mu^b W_\nu^c$, where $g_2$ is the SU(2) gauge coupling constant and $f^{abc}$ are its structure constants. The SU(2) generators are given by  $T^a=\sigma^a/2$ with $\sigma^a$ being the Pauli  matrices, and are normalized such that $\mathrm{Tr}[T^a T^b] = (1/2) \delta^{ab}$. 
${\tilde F}^{\mu\nu} = \epsilon^{\mu \nu \rho \sigma} F_{\rho\sigma}/2 \sqrt{-g}$ and ${\tilde W}^{\mu\nu \ a} = \epsilon^{\mu \nu \rho \sigma} W_{\rho\sigma}^a/2\sqrt{-g}$ are their duals. 
Here, $g$ denotes the determinant of the metric $g_{\mu\nu}$ and $\epsilon^{\mu\nu\rho\sigma}$ is the totally antisymmetric tensor with $\epsilon^{0123} = 1$.
The fields $L_i$ and $e_{Ri}$ are the left-handed SU(2) doublets and right-handed SU(2) singlets, respectively.
Their charge assignments are summarized in Tab.~\ref{tab1} and 
ensure the cancellation of all gauge anomalies. 
\begin{table}
\caption{Charge assignments of the Weyl fermions}
\label{tab1}
\centering
\begin{tabular}{|c||c|}
\hline fermion & (SU(2), U(1)) \\
\hline\hline
$L_1$ & (${\bm 2},  -1/2$) \\
 $e_{R1}$ &(${\bm 1}, -1$) \\
\hline $L_2$ & (${\bm 2},  1/2$) \\
 $e_{R2}$ &(${\bm 1}, 1$) \\
\hline 
\end{tabular}
\end{table}
We assume that they are massless and neglect all chirality-flipping interactions throughout our analysis. 
The parameter $f_a$ is the axion decay constant, while $\alpha_1 \equiv g_1^2/4\pi$ and $\alpha_2 \equiv g_2^2/4\pi$ 
are the fine structure constants of the U(1) and SU(2) gauge interactions, respectively. 
The dimensionless parameters $c_A$ and $c_W$ characterize the axion coupling to gauge fields. 
We work in a field basis in which the derivative couplings between the axion and fermion currents vanish. 
Note that physical observables are independent of this choice of basis~\cite{Domcke:2020kcp}. 
We use the mostly minus metric convention $g_{\mu\nu} = (+, -,-,-)$. 

Let us consider the case where the system is in a thermal plasma at temperature $T$.
We require $T\ll f_a$ to justify the existence of the Chern-Simons coupling. 
Then we describe the dynamical degrees of freedom by the axion field $\phi$, the fermion number currents $j^\mu_{L_i}$ and $j^\mu_{e_{Ri}}$, and the electric and magnetic fields ${\bm E}$ and ${\bm B}$. 
We suppose that fermions are in kinetic equilibrium at temperature $T$ such that they are characterized by chemical potentials $\mu_{L_i}$ and $\mu_{e_{Ri}}$. 
In a similar way to Ref.~\cite{Hirono:2015rla}, we assume that the spatial dependence of the chemical potential as well as the axion is negligibly small.

The evolution of the system can be described as follows. 
Let us start from the equation of motion for the background fields, the axion and the U(1) gauge field, as
\begin{align}
    & {\ddot \phi}+ \frac{\partial V}{\partial \phi} = c_A \frac{\alpha_1}{4 \pi f_a} \left\langle F_{\mu\nu} {\tilde F}^{\mu\nu} \right\rangle + c_W \frac{\alpha_2}{4 \pi f_a} \left\langle \mathrm{Tr} [ W_{\mu\nu}{\tilde W}^{\mu\nu}] \right\rangle,  \\
    & \partial_\mu F^{\mu\nu} -c_A \frac{\alpha_1}{\pi f_a} \partial_\mu \phi {\tilde F}^{\mu \nu} = g_1\sum_{i=1,2}\left(Q_{L_i} \left\langle L_i^\dagger {\bar \sigma}^\nu L_i \right\rangle + Q_{e_{Ri}}\left\langle e_{Ri}^\dagger \sigma^\nu e_{Ri} \right\rangle\right)  \notag \\
    & \quad \quad \quad \quad \quad \quad \quad \quad \quad \quad \quad \equiv g_1 \sum_{i=1,2}\left(Q_{L_i} \left\langle j^\nu_{L_i} \right\rangle + Q_{e_{Ri}} \left\langle j^\nu_{e_{Ri}} \right\rangle \right) \equiv \left\langle j^\nu_{U(1)}\right\rangle, 
\end{align}
where $Q_{L_1}=-1/2,  Q_{L_2}=1/2, Q_{e_{R1}}=-1,$ and $Q_{e_{R2}}=1$ are the U(1) charges of $L_i$ and $e_{Ri}$, respectively.
$j^\mu_{L_i} = L_i^\dagger {\bar \sigma}^\mu L_i$ and $j^\mu_{e_{Ri}} = e_{Ri}^\dagger \sigma^\mu e_{Ri}$ are the respective fermion currents and $j^\mu_{U(1)}$ is the electric current for the U(1) gauge symmetry. 
The evolution of fermions is described by the current equation that takes into account the chiral anomaly~\cite{Adler:1969gk,Bell:1969ts}, 
\begin{align}
   \langle  \partial_\mu j^\mu_{L_1} \rangle &= g_L  Q_{L_1}^2 \frac{\alpha_1}{4 \pi}\left\langle F_{\mu\nu} {\tilde F}^{\mu\nu} \right\rangle + \frac{\alpha_2}{4 \pi} \left\langle \mathrm{Tr} [ W_{\mu\nu} {\tilde W}^{\mu\nu}] \right\rangle, \label{eq:L1currenteq}\\
   \langle  \partial_\mu j^\mu_{L_2} \rangle &= g_L  Q_{L_2}^2 \frac{\alpha_1}{4 \pi}\left\langle F_{\mu\nu} {\tilde F}^{\mu\nu} \right\rangle + \frac{\alpha_2}{4 \pi} \left\langle \mathrm{Tr} [ W_{\mu\nu} {\tilde W}^{\mu\nu}] \right\rangle, \label{eq:L2currenteq}\\
   \langle  \partial_\mu j^\mu_{e_{R1}} \rangle &=  - g_{e_R}  Q_{e_{R1}}^2 \frac{\alpha_1}{4 \pi}\left\langle F_{\mu\nu} {\tilde F}^{\mu\nu} \right\rangle, \label{eq:eR1currenteq}\\
   \langle  \partial_\mu j^\mu_{e_{R2}} \rangle &=  - g_{e_R}  Q_{e_{R2}}^2 \frac{\alpha_1}{4 \pi}\left\langle F_{\mu\nu} {\tilde F}^{\mu\nu} \right\rangle,  \label{eq:eR2currenteq}
\end{align}
where $g_{L}=2$ and $g_{e_{R}} = 1$ are the internal degrees of freedom of $L_i$ and $e_{Ri}$, respectively. The brackets represent the spatial average for the U(1) gauge field and the expectation value for the SU(2) gauge field and currents in the thermal media. One can check that the total electric current, $j^\mu_{U(1)}$, is conserved, as expected.

Let us now evaluate the expectation value of the operators. Using the linear response theory, one can show that the thermal expectation value of the Chern-Pontryagin density of the SU(2) gauge field in the presence of the homogeneous axion dynamics is 
related to the fermion chemical potentials and the axion velocity as~\cite{Domcke:2020kcp}
\begin{equation}
      \frac{\alpha_2}{4 \pi} \left\langle \mathrm{Tr} [ W_{\mu\nu} {\tilde W}^{\mu\nu}] \right\rangle= - \frac{\Gamma_\mathrm{sph}}{2} \left(\frac{\mu_{L_1}+\mu_{L_2}}{T}+\frac{c_W{\dot \phi}}{f_a T}\right),  \label{eq:EVofCPDSU2}
\end{equation}
where $\Gamma_\mathrm{sph}$ is nothing but the sphaleron rate~\cite{Manton:1983nd,Klinkhamer:1984di,Kuzmin:1985mm}. 
At high temperature, it is estimated as~\cite{Arnold:1987mh,Arnold:1996dy}
\begin{equation}
    \Gamma_\mathrm{sph} \simeq \alpha_2^5 T^4. \label{eq:sphrate}
\end{equation}
Here we follow the notation in Ref.~\cite{Domcke:2020kcp}, 
where we have the factor 1/2. The zeroth component of the fermion current is nothing but its number density. In the regime $|\mu_{L_i/e_{Ri}}| \ll T$, it is approximated as
\begin{equation}
    \left\langle j_{L_i/e_{Ri}}^0 \right\rangle = n_{L_i/e_{Ri}}
\simeq\frac{g_{L/e_{R}}\mu_{L_i/e_{Ri}} T^2}{6}. 
\end{equation}
The spatial component of the fermion current consists of the Ohmic current and the chiral magnetic effect~\cite{Vilenkin:1980fu,Fukushima:2008xe}, and its divergence vanishes for the homogeneously distributed chemical potentials. 
Note that if we start from the charge-neutral initial condition, 
\begin{equation}
    \left\langle j^0_{U(1)}\right\rangle = 0, 
\end{equation}
it is preserved during the evolution of the system due to the U(1) conservation. The spatial part of the U(1) current is estimated as
\begin{equation}
    \left\langle j^i_{U(1)}\right\rangle  = \sigma_{U(1)} E^i+ \frac{\alpha_1}{\pi} \mu_5 B^i, 
\end{equation}
where the former contribution is the Ohmic current with the electric conductivity $\sigma_{U(1)}$, which is estimated at high temperature as~\cite{Arnold:2000dr} 
\begin{equation}
    \sigma_{U(1)} \simeq \frac{T}{g_1^2 \log g_1^{-1}}, \label{eq:elecond}
\end{equation}
while the latter is the chiral magnetic effect with the chiral chemical potential, 
\begin{equation}
    \mu_5 \equiv \sum_i \left(
    g_{e_R}Q_{e_{Ri}}^2\mu_{e_{Ri}}
    -
    g_L Q_{L_i}^2\mu_{Li} \right).  
\end{equation}

From Eqs.~\eqref{eq:L1currenteq}, \eqref{eq:L2currenteq}, \eqref{eq:eR1currenteq}, \eqref{eq:eR2currenteq} and \eqref{eq:EVofCPDSU2}, one finds that the current equations for $L_1$ and $L_2$, as well as $e_{R1}$ and $e_{R2}$ are identical. 
Consequently, if the initial chemical potentials satisfy $\mu_{L_1}=\mu_{L_2}(=\mu_L)$ and $\mu_{e_{R1}} = \mu_{e_{R2}}(=\mu_{e_R})$, these relations are preserved throughout the evolution. The opposite U(1) charges of the two sectors then ensure charge neutrality. With the expectation values of the background quantities, the evolution equations for this coupled system reduce to
\begin{align}
{\dot \mu_L} & =\frac{\alpha_1}{4 \pi} \frac{Q_L^2}{T^2 / 6}\left\langle F_{\mu \nu} \tilde{F}^{\mu \nu}\right\rangle- \frac{\Gamma_\mathrm{sph}}{2 g_LT^2 / 6}\left(\frac{2\mu_L}{T}+\frac{c_W \dot{\phi}}{f_a T}\right), \label{eq:muLevo}\\
{\dot \mu_{e_R}} & =- \frac{\alpha_1}{4 \pi} \frac{Q_{e_R}^2}{T^2 / 6}\left\langle F_{\mu \nu} \tilde{F}^{\mu \nu}\right\rangle, \label{eq:muRevo}\\
\dot{\boldsymbol{B}} & =\frac{1}{\sigma_{U(1)}}\left(\nabla^2 \boldsymbol{B}+\frac{\alpha_1}{\pi} \boldsymbol{\nabla} \times\left[\left(\mu_5-c_A \frac{\dot{\phi}}{f_a}\right) \boldsymbol{B}\right]\right), \label{eq:Bevo}\\
\ddot{\phi}+V^{'}_\phi & =c_A \frac{\alpha_1}{4 \pi f_a}\left\langle F_{\mu \nu} \tilde{F}^{\mu \nu}\right\rangle-\frac{c_W}{f_a} \frac{\Gamma_\mathrm{sph}}{2}\left(\frac{2\mu_L}{T}+\frac{c_W \dot{\phi}}{f_a T}\right), \label{eq:axevo}
\end{align}
where
\begin{align}
 \mu_5 &= \sum_i \left(
    g_{e_R}Q_{e_{Ri}}^2\mu_{e_{R}}
    -
    g_L Q_{L_i}^2\mu_{L} \right) = 2 \mu_{e_R}-\mu_L \label{eq:mu5def}\\
\left\langle F_{\mu \nu} \tilde{F}^{\mu \nu}\right\rangle & =\frac{-4}{\sigma} \left( \left\langle \boldsymbol{B} \cdot \nabla \times \boldsymbol{B} \right\rangle -\frac{\alpha_1}{\pi}\left(\mu_5-\frac{c_A \dot{\phi}}{f_a}\right) \left\langle \boldsymbol{B}^2 \right\rangle \right), \label{eq:averageCP}
\end{align}
Here we define the electric and magnetic fields by $F^{0i} = - E^i$ and $F^{ij}=-\epsilon^{ijk} B^k$, with $\epsilon^{ijk}=1$, 
such that $F_{\mu\nu} {\tilde F}^{\mu\nu} = -4 {\bm E} \cdot {\bm B}$. 
We also consider the high-conductivity regime in which the magnetohydrodynamic approximation is valid and the displacement current ${\dot{\bm{E}}}$ can be neglected in the modified Maxwell equations. 
The electric field is then written in terms of the magnetic field as
\begin{equation}
    {\bm E} = \frac{1}{\sigma_{U(1)}} \left( {\bm \nabla} \times {\bm B} - \frac{\alpha_1}{\pi}\left(\mu_5-\frac{c_A \dot{\phi}}{f_a}\right) {\bm B} \right). 
\end{equation}
These coupled equations are closed and we expect that they drive the system in the following way. The rolling axion provides the driving source of the system. Through its CP-odd couplings, the axion background biases the production of U(1) gauge-field configurations with nonzero Chern--Simons number as well as the left-handed leptons (Eqs.~\eqref{eq:muLevo} and \eqref{eq:Bevo}). Changes in the U(1) gauge-field topology are converted into fermionic asymmetries through the anomaly equations (Eqs.~\eqref{eq:muLevo} and \eqref{eq:muRevo}) and also backreact on the axion dynamics (Eq.~\eqref{eq:axevo}). The resulting chiral asymmetry in turn feeds back into the gauge-field evolution through the chiral magnetic effect (Eq.~\eqref{eq:Bevo}) and the axion dynamics through the sphaleron process (Eq.~\eqref{eq:axevo}), completing the coupled dynamical system.

While the setup adopted here is a toy model, we expect that it captures the essential properties of the Standard Model plasma. In the Standard Model of particle physics, the right-handed electron is weakly coupled to other particles, and for $T>100$ TeV, the rate of its Yukawa interaction are sufficiently slow such that it decouples~\cite{Campbell:1992jd}. Consequently, Eq.~\eqref{eq:muRevo} holds. On the other hand, other fermions are strongly coupled through Yukawa and gauge interactions, such that their chemical potentials can be characterized by a single parameter (in the absence of any flavored $B-L$ asymmetries)~\cite{Buchmuller:2001sr,Domcke:2020quw}. Through the Chern-Simons coupling, we expect that its effective evolution equation has a form similar to Eq.~\eqref{eq:muLevo}, with different numerical coefficients. The chiral chemical potential has also a similar form to Eq.~\eqref{eq:mu5def}, once more, with different coefficients; see also the discussions in the wash-in leptogenesis~\cite{Domcke:2020quw}. Therefore, we expect that in the high-temperature Standard Model plasma, the effective evolution equations should be similar to those in our toy model, with just different numerical coefficients, which do not affect the basic properties of the evolution of the system studied in the following.

\subsection{Properties of the system}
Several general properties can also be derived from the evolution equations. First, the chiral anomaly leads to modified conservation laws involving the magnetic helicity. We define the magnetic helicity as
\begin{equation}
    \mathcal{H}_\mathrm{m} \equiv \int \mathrm{d}^3 x {\bm A} \cdot {\bm B}, 
\end{equation}
where ${\bm A}$ is the vector potential of the U(1) gauge field.   The spatially averaged Chern–Pontryagin density is related to the magnetic helicity through
\begin{equation}
    \langle F_{\mu\nu} {\tilde F}^{\mu\nu} \rangle = \frac{1}{V} \int \mathrm{d}^3 x F_{\mu\nu} {\tilde F}^{\mu\nu} = 2 \frac{\mathrm{d}}{\mathrm{d} t} \frac{\mathcal{H}_\mathrm{m}}{V} = 2 {\dot h}_\mathrm{m},  
\end{equation}
where $V$ is the spatial volume and $h_\mathrm{m}\equiv\mathcal H_{\mathrm m}/V$ denotes the magnetic helicity density. 
Here, we have assumed that the boundary terms vanish, as is the case for fields that decay sufficiently rapidly at spatial infinity or satisfy suitable boundary conditions.
Although the integrand of the magnetic helicity ${\bm A} \cdot {\bm B}$ is gauge dependent, the magnetic helicity itself is gauge invariant under these boundary conditions.
Consequently, Eq.~\eqref{eq:muRevo} yields the conservation law, 
\begin{equation}
    \frac{\mathrm{d}}{\mathrm{d}t} \left(\frac{T^2}{6} \mu_{e_R} +\frac{\alpha_1}{2 \pi} Q_{e_R}^2 h_\mathrm{m}\right) =0. \label{eq:conshel}
\end{equation}
In the absence of the axion potential $V_\phi$, Eqs.~\eqref{eq:muLevo}, \eqref{eq:muRevo}, and \eqref{eq:axevo} yield another conservation law,
\begin{equation}
     \frac{\mathrm{d}}{\mathrm{d}t} \left(f_a {\dot \phi} - \frac{c_A \alpha_1}{2\pi} h_\mathrm{m}-c_Wg_L \frac{T^2}{6} \left(\mu_L + \frac{Q_L^2}{Q_{e_R}^2}\mu_{e_R}\right)\right)=0. \label{eq:consPQ}
\end{equation} 
The evolution of the system can then be understood as the redistribution of the conserved charges among 
axion charge $f_a {\dot \phi}$, magnetic helicity density $h_\mathrm{m}$, and fermion numbers $n_i = g_i \mu_i T^2/6$.

Next, we examine the equilibrium state of the system. 
From Eq.~\eqref{eq:averageCP} we find that the spatially averaged Chern-Pontryagin density of the U(1) gauge field vanishes 
in the long-wavelength limit of the magnetic field, ${\bm \nabla} \times {\bm B} \rightarrow 0$ and if
\begin{equation}
    \mu_5 = \frac{c_A {\dot \phi}}{f_a}. \label{eq:mu5eq}
\end{equation}
Meanwhile, the contribution from the sphaleron processes vanishes when
\begin{equation}
    \mu_L = -\frac{c_W}{2 f_a}{\dot \phi}. \label{eq:muLeq}
\end{equation}
These two conditions are simultaneously satisfied when
\begin{equation}
    \mu_{e_R} = \frac{2c_A-c_W}{4} \frac{\dot \phi}{f_a}. \label{eq:muReq}
\end{equation}
It also implies that a non-zero magnetic helicity remains as
\begin{equation}
    h_\mathrm{m} = - \frac{\pi(2c_A-c_W)}{12 \alpha_1 Q_{e_R}^2} \frac{{\dot \phi}T^2} {f_a} \label{eq:hmeq}
\end{equation}
if $c_W \not = 2 c_A$. 
Under these conditions, 
Eq.~\eqref{eq:Bevo} shows that the magnetic field evolution becomes increasingly slow as its characteristic wavenumber approaches zero. 
An important feature of this limit is that magnetic helicity can remain finite even as the magnetic energy density, $\rho_{\mathrm m}=\langle\boldsymbol B^2\rangle/2$, approaches zero.
This follows from the fact that magnetic helicity involves one fewer spatial derivative than magnetic energy when expressed in terms of the vector potential. 
It is therefore natural to expect an inverse transfer of magnetic helicity toward progressively larger length scales, as discussed in Refs.~\cite{Hirono:2015rla,Hirono:2025dhz}.
At the same time, the relation between the axion velocity and fermion chemical potentials would approach the equilibrium state given by Eqs.~\eqref{eq:muLeq} and \eqref{eq:muReq}. 
These considerations suggest that the interplay between the fermion chemical potentials, the axion velocity, and magnetic helicity may drive the system toward a long-wavelength regime characterized by approximately conserved magnetic helicity. In the next section, we investigate the dynamical evolution toward this regime in more detail.

Throughout this work, we neglect the plasma velocity field to isolate the inverse transfer of magnetic helicity driven by the chiral anomaly, following Refs.~\cite{Hirono:2015rla,Hirono:2025dhz}. This allows us to investigate the coupled evolution of the axion, fermion asymmetries, and magnetic fields without the additional effects of fluid turbulence. Sufficiently strong magnetic fields may induce fluid motion through the Lorentz force, ${\bm j}_{U(1)} \times {\bm B}$. 
Incorporating magnetohydrodynamic turbulence is beyond the scope of the present analysis and is left for future investigation. 

\section{Analytical estimates of the evolution of the system}
\label{sec:AnalyticEstimates}

As has been discussed in the introduction, we are mainly interested in the situation
when initially the axion dynamics is induced in a similar idea to the kinetic misalignment mechanism~\cite{Co:2019jts}, 
while no net magnetic helicity and  fermion asymmetry exist.

\subsection{Expansion of the magnetic field with the Chandrasekhar-Kendall states}
To study the evolution of the system, we work in momentum space.
For concreteness, we expand the magnetic field with respect to the Chandrasekhar-Kendall (CK) states ${\bm W}^\pm_{lm} ({\bm x};k)$~\cite{1957ApJ...126..457C}, which are the eigen-functions of the curl operator. Since CK states have definite helicity, they provide a convenient basis for studying helical magnetic fields. Explicitly, a single CK state can be expressed as a linear combination of the toroidal field ${\bm T}({\bm x};k)$ and the poloidal field ${\bm P}({\bm x};k)$, 
\begin{align}
    &{\bm W}^\pm_{lm}({\bm x};k)  \equiv {\bm T}_{lm}({\bm x};k) \mp \mathrm{i} {\bm P}_{lm}({\bm x};k), \\
    \text{with} \quad &  {\bm T}_{lm} ({\bm x};k)\equiv j_l(kr) {\bm X}_{lm} (\theta, \phi), \quad  {\bm P}_{lm}({\bm x};k)\equiv \frac{\mathrm{i}}{k} {\bm \nabla} \times {\bm T}_{lm} ({\bm x};k), 
\end{align}
where we adopt the three-dimensional spherical polar coordinates, ${\bm x} = (r, \theta, \phi)$ and $j_l (kr)$ is the spherical Bessel function. ${\bm X}_{lm} (\theta, \phi)$ is defined as
\begin{equation}
    {\bm X}_{lm} (\theta, \phi) \equiv \frac{1}{\sqrt{l(l+1)}} {\bm L} [Y_{lm} (\theta, \phi)], \quad {\bm L}  \equiv - \mathrm{i} ({\bm r} \times {\bm \nabla}), 
\end{equation}
where $Y_{lm} (\theta, \phi)$ is the spherical harmonic. $l=1,2,3, \ldots$ and $m=-l,\ldots,l$ label the angular dependence of the mode.
One can easily confirm that ${\bm W}^\pm_{lm}({\bm x};k)$ is an eigenstate of the curl operator, 
\begin{equation}
\nabla\times\boldsymbol{W}_{lm}^{s}(\boldsymbol{x};k)=sk\,\boldsymbol{W}_{lm}^{s}(\boldsymbol{x};k), \qquad \nabla\cdot\boldsymbol{W}_{lm}^{s}(\boldsymbol{x};k)=0,
\end{equation}
where $s=\pm$ labels the helicity. 
They also form a complete basis and satisfy the orthogonality relation,
\begin{equation}
\int \mathrm{d}^3x\,\boldsymbol{W}_{lm}^{s*}(\boldsymbol{x};k)\cdot\boldsymbol{W}_{l'm'}^{s'}(\boldsymbol{x};k')=\frac{\pi}{k^2}\delta(k-k')\delta_{ll'}\delta_{mm'}\delta_{ss'}, \quad s,s' = +, -.  
\end{equation}

The magnetic field can then be expanded as
\begin{equation}
\boldsymbol{B}(\boldsymbol{x},t)=\sum_{s=\pm}\sum_{l,m}\int_0^\infty\frac{\mathrm{d}k}{\pi}k^2\alpha_{lm}^{s}(k,t)\boldsymbol{W}_{lm}^{s}(\boldsymbol{x};k).
\end{equation}
With the property of the CK states, the vector potential ${\bm A}({\bm x},t)$ that satisfies ${\bm \nabla} \times {\bm A} = {\bm B}$ is written as
\begin{equation}
\boldsymbol{A}(\boldsymbol{x},t)=\sum_{s=\pm}\sum_{l,m}\int_0^\infty\frac{\mathrm{d}k}{\pi}s k\alpha_{lm}^{s}(k,t)\boldsymbol{W}_{lm}^{s}(\boldsymbol{x};k).
\end{equation}
Consequently, the magnetic helicity is now written as
\begin{align}
h_\mathrm{m}(t)&=  \int_0^\infty\frac{\mathrm{d}k}{\pi}k\,(g_+(k,t)-g_-(k,t)) \notag \\
    &= \int_0^\infty\frac{\mathrm{d}k}{\pi}k\,g(k,t)\\
      &=h_+(t)-h_-(t)
\end{align}
where the magnetic helicity spectrum $g(k,t)$ is defined as
\begin{equation}
 g(k,t)=g_+(k,t)-g_-(k,t), \quad \text{with} \quad g_s(k,t)=\sum_{l,m}|\alpha_{lm}^{s}(k,t)|^2. 
\end{equation}
The energy density of the magnetic field is also related to $g^s(k,t)$ as
\begin{align}
    E_B&=\frac{1}{2 V} \int \mathrm{d}^3 x \boldsymbol{B}^2 \notag \\
       &=\frac{1}{2} \int \mathrm{d} k \frac{k^2}{\pi} (g_+(k,t)+g_-(k,t)). \label{eq:magneticenergy}
\end{align}
One can see that the energy cost for a CK state $W^s({\bm x},k)$
to carry one unit of helicity is $k/2$, and smaller $k$ is energetically stable. 
The spatially averaged Chern-Pontryagin density is also evaluated as 
\begin{equation}
        \langle F_{\mu\nu} {\tilde F}^{\mu\nu} \rangle = \frac{1}{V} \int \mathrm{d}^3 x F_{\mu\nu} {\tilde F}^{\mu\nu} = 2 {\dot h}_\mathrm{m} =2  \int \frac{\mathrm{d}k}{\pi} k ({\dot g}_+(k,t) - {\dot g}_-(k,t)),  \label{eq:CPdensityModeEx}
\end{equation}
which suggests the evolutions of the chemical potential (Eqs.~\eqref{eq:muLevo} and \eqref{eq:muRevo}) need the information of all the $k$ modes of the magnetic field. 
The non-linearlity of the evolution of the system is solely implemented in the spatially averaged Chern-Pontryagin density which is introduced in the evolution equations of chemical potentials (and axion).

With this expansion, the magnetic field evolution equation (Eq.~\eqref{eq:Bevo}) is rewritten in terms of those for $\alpha^s_{lm}$ as 
\begin{equation}
\label{mode evolution}
\partial_t \alpha_{l m}^{ \pm}(k, t)=\sigma_{U(1)}^{-1}\left[-k^2 \pm \sigma_A(t) k\right] \alpha_{l m}^{ \pm}(k, t), 
\end{equation}
where $\sigma_A(t)$ is the chiral magnetic conductivity defined as
\begin{equation}
    \sigma_A(t) \equiv\frac{\alpha_1}{\pi} (\mu_5 - c_A \frac{\dot \phi}{f_a}). 
\end{equation}
While at first glance, Eq.~\eqref{mode evolution} looks like a linear equation, $\mu_5$ in $\sigma_A$ needs the information of all the $k$ modes (Eqs.~\eqref{eq:muLevo}, \eqref{eq:muRevo}, and \eqref{eq:CPdensityModeEx}), 
as is mentioned in the above.
In the case when $\sigma_A$ is positive, all the negative helicity modes $\alpha_{l m}^{-}(k, t)$ decay exponentially. 
For the positive helicity modes, $\alpha_{l m}^{+}(k, t)$, high-frequency modes with momenta $k>\sigma_A$ also decay exponentially while soft helicity modes with momenta $k<\sigma_A$ will grow exponentially, 
which is known as the chiral instability. In the case when $\sigma_A$ is negative, the role of the positive and negative helicity modes is reversed, but other features are identical.

\subsection{Characteristic time scale and three regimes of the evolution of the system}

Now we are ready to investigate the dynamics of the system. 
As has been argued, let us consider the initial condition with non-zero axion velocity ${\dot \phi}<0$ (which guarantees that $\sigma_A>0$) and vanishing fermion chemical potentials, $\mu_L=\mu_{e_R} = 0$, and vanishing magnetic helicity. 
We allow to have initial non-helical magnetic field such that $\alpha_{lm}^+(k) = \alpha_{lm}^-(k)=\alpha_{lm,I}^\pm(k)$ 
or $g_+ (k) = g_-(k)=g_{\pm,I}(k)$. 
We suppose that the initial magnetic field has a peak wavenumber at $k_\mathrm{peak,I}$, such that the initial magnetic field energy is approximated as
\begin{equation}
    E_B \sim \frac{k_\mathrm{peak,I}^3}{\pi} g_{\pm, I}(k_\mathrm{peak,I}). 
\end{equation}

The system is characterized by several time scales, which split its evolution into several regimes.
First, the initial non-helical magnetic fields decay exponentially as
\begin{equation}
    E_B \propto \exp \left[- \frac{2 k_\mathrm{peak,I}^2}{\sigma_{U(1)}} t \right], 
\end{equation}
which gives a characteristic timescale, 
\begin{equation} \label{eq:t_diss}
    t_\mathrm{diss} = \frac{\sigma_{U(1)}}{2 k_\mathrm{peak,I}^2}. 
\end{equation}
At $t<t_\mathrm{diss}$, magnetic fields are almost frozen, while the magnetic helicity grows linearly through the difference 
between the decay rate sof the positive and negative modes in Eq.~\eqref{mode evolution} as 
\begin{align}
    h_\mathrm{m}(t) &\simeq {\dot h}_\mathrm{m} t \simeq \frac{k_\mathrm{peak,I}^2}{\pi} ({\dot g}_+(k_\mathrm{peak,I}) -{\dot g}_-(k_\mathrm{peak,I})) t \notag \\ 
    &\simeq - \frac{4 c_A\alpha_1k_\mathrm{peak,I}^3 g_{\pm,I}(k_\mathrm{peak,I}){\dot \phi} }{\sigma_{U(1)} f_a \pi^{2}} t \simeq - \frac{4 c_A \alpha_1 {\dot \phi}} {\sigma_{U(1)}f_a \pi}  E_B t, \label{eq:hmstage1}
\end{align}
where we have approximated as $\sigma_A \simeq -(\alpha_1/\pi)c_A{\dot \phi}/f_a$ around the initial time when the chemical potential is sufficiently small and $E_B$ and ${\dot \phi}$ are almost constant. 
$\mu_L$ also grows linearly as
\begin{equation}
    \mu_L (t) \simeq -\frac{3 c_W\Gamma_\mathrm{sph}}{g_L T^3 f_a } {\dot \phi}t, \label{eq:muLstage1}
\end{equation}
where we have approximated that $|\mu_L| \ll |c_W {\dot \phi}| / f_a $ and supposed that the averaged U(1) Chern-Pontryagin density is negligibly small; see Eq.~\eqref{eq:muLevo}. 
Through the conservation law (Eq.~\eqref{eq:conshel}), we find $\mu_{e_R}$ also grows linearly as
\begin{equation}
    \mu_{e_R} (t) = -\frac{3 \alpha_1}{\pi T^2} Q_{e_R}^2 h_\mathrm{m}(t)  =  \frac{3 \alpha_1^{2}}{\pi^{2} T^2} Q_{e_R}^2 \frac{4 c_A {\dot \phi}}{ \sigma_{U(1)}f_a } E_B t. \label{eq:muerstage1}
\end{equation}
We find that for $\Gamma_\mathrm{sph}/T^4 \gg E_B / \sigma_{U(1)} T$, which is the case of our interest, 
$|\mu_L| T^2 \gg \alpha_1 |h_\mathrm{m}| \sim |\mu_{e_R}| T^2$, 
where we omitted the parameters of order of unity, such as $Q_{e_R}$. 
As long as 
\begin{equation}
    f_a \gg \left(\frac{c_W^2 \Gamma_\mathrm{sph} \sigma_{U(1)}}{4 T k_\mathrm{peak,I}^2} \right)^{1/2}, 
\end{equation}
the backreaction on the axion dynamics is negligible at $t<t_\mathrm{diss}$, 
which can be checked by the conservation law Eq.~\eqref{eq:consPQ}. 
This condition is automatically satisfied for $f_a \gg T$ and $c_W=\mathcal{O}(1)$, given that $t_{\rm diss}\ll t_{\rm WS}$, as assumed here.

At $t>t_\mathrm{diss}$, for a while the magnetic energy and helicity, and hence $\mu_{e_R}$,  gradually decay due to the Ohmic diffusion, 
while $\mu_L$ continues to  grow linearly. 
During the evolution, however, as long as the backreaction on the axion dynamics is negligible, $\sigma_A$ is comparable to ${\dot \phi}/f_a$. 
Non-zero $\sigma_A$ gives rise to the chiral instability through Eq.~\eqref{mode evolution} at the scale 
\begin{equation}
    k_\mathrm{CI} \simeq \frac{\sigma_A}{2} \simeq \frac{-c_A\alpha_1{\dot \phi}}{2 \pi f_a}. 
\end{equation}
This instability gives rise to the amplification 
of the magnetic field as
\begin{equation}
    h_\mathrm{m}, E_B \propto \exp \left[\frac{\sigma_A^2}{2 \sigma_{U(1)}} t \right]
\end{equation}
at the scale $k=k_\mathrm{CI}$, whose time scale is evaluated as 
\begin{equation} \label{eq:TimeCI}
    t_\mathrm{CI} = \frac{4 \sigma_{U(1)}}{\sigma_A^2} \simeq \frac{4 \pi^2 \sigma_{U(1)} f_a^2} {c_A^2 \alpha_1^2{\dot \phi}^2}. 
\end{equation}
This instability gives non-negligibly large averaged U(1) Chern-Pontryagin density, leading to the exponential growth of the fermion chemical potentials.

This exponential growth terminates when the chiral chemical potential approaches its equilibrium value given by Eq.~\eqref{eq:mu5eq}, 
\begin{equation}\label{eq:TimeIT}
    t_\mathrm{IT} \simeq \frac{2 \sigma_{U(1)}}{\sigma_A^2} \log \left| \frac{\pi {\dot \phi}T^2}{h_\mathrm{m} (t_\mathrm{CI}) \alpha_1 f_a} \right| = \frac{t_\mathrm{CI}}{2} \log \left| \frac{\pi {\dot \phi}T^2}{h_\mathrm{m} (t_\mathrm{CI}) \alpha_1 f_a}  \right|,   
\end{equation}
where we have omitted the parameters of order of unity, $c_A$ and $c_W$. 
If inverse transfer occurs such that the characteristic scale of the magnetic field becomes longer and longer, the magnetic helicity $h_\mathrm{m}$ and $\mu_{e_R}$ individually become approximately conserved quantities. In the next subsection we will analytically investigate the properties of the inverse transfer of the magnetic fields, if ever, and numerically confirm it in the next section. 
Once $\mu_5$ reaches the equilibrium value, the fermion chemical potential becomes of order of $|\mu_L| \sim |\mu_{e_R}| \sim |{\dot \phi}|/f_a$, 
while the magnetic helicity has the value satisfying $|h_\mathrm{m}| \sim T^2  \mu_{e_R} /\alpha_1$, see Eq.~\eqref{eq:conshel}. 
From the condition $T\ll f_a$ and the conservation law Eq.~\eqref{eq:consPQ}, 
we find that the backreaction on the axion dynamics should be tiny. 
The individual chemical potential does not have to reach  the equilibrium value at that time. 
From Eq.~\eqref{eq:muLevo}, we find that $\mu_L$ reaches its equilibrium value through the sphaleron process, whose time scale is 
\begin{equation}\label{eq:t_ws}
    t_\mathrm{WS} \simeq \frac{g_L T^3}{6\Gamma_\mathrm{sph}}. 
\end{equation}
If the sphaleron rate is relatively small and ${\dot \phi}$ is large, $t_\mathrm{WS}$ can be much larger than $t_\mathrm{CI}$.
Even if $\mu_{e_R}$ has not reached the equilibrium values at the time of the chiral instability, $\mu_5$ obtains a value of the same order such that $\sigma_A$ becomes canceled. As a result, the estimate for $t_\mathrm{IT}$ (Eq.~\eqref{eq:TimeIT}) approximately holds.

In summary, we expect that the evolution of the system can be divided into the following regimes.

\begin{enumerate}
\item{\textbf{Stage I: Frozen magnetic energy regime}}

Stage I is the regime when the magnetic field is almost frozen.
However, due to the chiral conductivity, which gives slight but different decay rates for positive and negative helicity modes, 
the total magnetic helicity grows linearly during this stage. 
This regime terminates when the Ohmic dissipation becomes significant at $t=t_\mathrm{diss}$.

\item{\textbf{Stage II: Chiral instability regime}}

During Stage II, the magnetic fields initially decay through Ohmic dissipation. 
Subsequently, one of the helicity modes is exponentially amplified by the chiral instability, 
while the other continues to decay. 
As a result, the magnetic field becomes nearly maximally helical.

\item{\textbf{Stage III: Self-similar inverse transfer regime}}

The exponential growth of the magnetic fields terminates when the chiral magnetic conductivity $\sigma_A$ becomes sufficiently small due to the cancellation of the axion velocity and chiral chemical potential amplified by the instability. 
After that the magnetic helicity would approximately be conserved. 
From the energetic argument in the above, we expect that the characteristic length scale of the magnetic fields becomes longer and longer, which, however, should be confirmed by numerical investigation.

\end{enumerate}

\subsection{Self-similar evolution and asymptotic state} \label{sec:AnalSelfSimilar}

Before presenting our numerical results, let us examine the expected self-similar evolution of the magnetic fields during Stage III, assuming that the inverse transfer takes place.
During this epoch, the magnetic helicity is expected to be approximately conserved. 
In this case, the evolution of the magnetic fields becomes identical to that studied in Ref.~\cite{Hirono:2015rla}. 
Here we summarize the arguments.
Let us suppose that the magnetic fields are dominated by a single helicity mode, $g_+(k,t)$ (in the case $\sigma_A>0$), and evolve 
in a self-similar way such that
\begin{equation}
    g(k,t) \simeq g_+(k,t) \sim t^\alpha {\tilde g}(t^\beta k). \label{eq:ScalingEq}
\end{equation}
Magnetic helicity is then expressed as
\begin{equation}\label{eq:Rescal_parameter_Relation}
    h_\mathrm{m}(t)=\int \frac{\mathrm{d} k}{\pi} k g(k)=\int \frac{\mathrm{d} k}{\pi} k t^\alpha \tilde{g}\left(t^\beta k\right)=t^{\alpha-2 \beta} \int \frac{\mathrm{d} x}{\pi} x\tilde{g}(x),  
\end{equation}
where we set $x \equiv t^\beta k$. In order for the magnetic helicity to be time independent, the exponents should satisfy
\begin{equation}
    \alpha = 2 \beta. \label{eq:scalerel}
\end{equation}
On the other hand, from the mode equation (Eq.~\eqref{mode evolution}), we find that $g_\pm(k,t)$ has a formal solution as

\begin{align}
g_\pm (k, t)&=g^I_\pm(k) \exp \left\{2 \sigma_{U(1)}^{-1}\left[-k^2 t \pm k \Theta(t)\right]\right\} \label{eq:FormalSolg}\\
\Theta(t)& \equiv \int_0^t \mathrm{d} t^{\prime} \sigma_A\left(t^{\prime}\right),  \label{eq:theta}
\end{align}
where $g_+^I(k)$ is the initial power spectrum of the positive helicity mode.  Eqs.~\eqref{eq:ScalingEq} and \eqref{eq:FormalSolg} match if the scaling exponent is given as 
\begin{equation}
    \beta=\frac{1}{2},  \label{eq:scalebeta}
\end{equation}
with the time evolution of $\Theta(t)$ being given as
\begin{equation}
    \Theta(t) \sim t^\beta = t^{1/2}. 
\end{equation}
This suggests that $\sigma_A(t)$ should evolve as
\begin{equation}
    \sigma_A(t) \propto t^{-1/2} \quad \text{or} \quad \Theta(t) = 2 \sigma_A(t) t. \label{eq:TimeEvoSigmaA}
\end{equation}

Substituting Eq.~\eqref{eq:TimeEvoSigmaA} into Eq.~\eqref{eq:FormalSolg}, we obtain
\begin{align}
    g(k, t) & =g_+^I(k) \exp \left\{2 \sigma_{U(1)}^{-1}\left[-k^2+2 \sigma_A(t)k\right] t\right\} \notag \\
& =g_+^I(k) \exp \left(\frac{2 \sigma_A^2(t) t}{\sigma_{U(1)}}\right) \exp \left\{-2 \sigma_{U(1)}^{-1}\left[k-\sigma_A(t)\right]^2 t\right\}. \label{eq:HelSpecSol1}
\end{align}
The width of the Gaussian function in Eq.~\eqref{eq:HelSpecSol1}, $\sqrt{\sigma_{U(1)}/t}$, becomes narrower and narrower, and hence the spectrum becomes more and more peaky at $k = k_\mathrm{peak}(t) \simeq \sigma_A(t) \propto t^{-1/2}$, such that it is approximated by a delta function, 

\begin{equation}
    g(k, t) \rightarrow \delta\left[k-k_{\text {peak }}(t)\right], 
\end{equation}
with the peak height growing proportionally to $t^\alpha = t$. 
Consequently, the envelope of the spectrum is expected to show a power-law behavior, $k^{-2}$. 
The energy density of magnetic fields is roughly evaluated as $E_B \simeq k_\mathrm{peak}^3 g(k_\mathrm{peak},t)$, and hence it should scale as $E_B \propto t^{-1/2}$.

\section{Numerical study of the evolution of the system} \label{sec:NumericalStudy}

In this section, we numerically solve the evolution equations with magnetic fields being expanded in the CK states and examine if 
the system follows the evolution analytically investigated in the previous section.
Within the approximations adopted above, different CK modes do not mix, and their evolution rates 
depend only on the wavenumber $k$ and helicity sign $s$, but not on the angular indices $l$ and $m$. We therefore restrict our numerical analysis to the $(l,m)=(1,1)$ sector and focus on the evolution of the spectra in $k$ space, without loss of generality for the evolution of the magnetic energy and helicity spectra.

We shall solve Eqs.~\eqref{eq:muLevo} to \eqref{eq:axevo}. 
For numerical efficiency, however, 
instead of solving Eq.~\eqref{mode evolution} for the magnetic field, which is equivalent to Eq.~\eqref{eq:Bevo}, we evaluate
$\Theta$ with Eq.~\eqref{eq:theta} and construct the magnetic field spectrum through Eq.~\eqref{eq:FormalSolg}. 
The spatially averaged Chern-Pontryagin density that appears in Eqs.~\eqref{eq:muLevo}, \eqref{eq:muRevo}, and \eqref{eq:axevo} is evaluated by Eq.~\eqref{eq:CPdensityModeEx}, where 
${\dot g}_\pm$ is calculated as
\begin{equation}
    {\dot g}_{\pm} (k,t)= 2 (\partial_t \ln \alpha^\pm_{11} (k,t))  g_{\pm} (k,t), \label{eq:gdot}
\end{equation}
with Eq.~\eqref{mode evolution}. 
Here  $g_\pm$ on the right-hand side is constructed with $\Theta(t)$, but not from $\alpha^\pm_{11}(k,t)$, 
which could be obtained by solving Eq.~\eqref{mode evolution}. 
To make the evolution equation dimensionless, 
we use the temperature $T$ as the unit of energy and set $T=1$.

Let us now show our numerical results. 
As a concrete example, we use the parameters, $\alpha_1=0.01, \alpha_2=0.03, \Gamma_\mathrm{sph}/T^4 =  10^{-7}, \sigma_{U(1)} = 50, f_a/T = 10, c_A=c_W=1$.
Initial conditions are set as $\mu_L=\mu_{e_R}=0, {\dot \phi}/f_a T = -0.5 $ for the fermions the and axion. 
For the magnetic fields, we adopt the following non-helical spectrum as the initial condition, 
\begin{equation}
    g_\pm^I (k) = A^I k^2 \mathrm{e}^{-2 k /k_\mathrm{peak}^I}, 
\end{equation}
with $A^I = 8.06 \times 10^{-3}$ and $k_\mathrm{peak}^I= 3\sigma_A^I =-3 \alpha_1 c_A {\dot \phi}|^I/\pi f_a $, where superscripts $I$ represent the initial value of the variables. 
This corresponds to a non-helical magnetic field with $h_\pm^I/T^3= 5 \times 10^{-13}$ and $E_B=4.77\times10^{-15}  $, motivated by the Hopfion solution~\cite{Ranada:1989wc}.
\begin{figure}[htbp]
\centering

\begin{subfigure}[t]{0.49\textwidth}
    \centering
    \parbox[c][0.3\textheight][c]{\linewidth}{
        \centering
        \includegraphics[width=\linewidth,height=0.45\textheight,
        keepaspectratio]{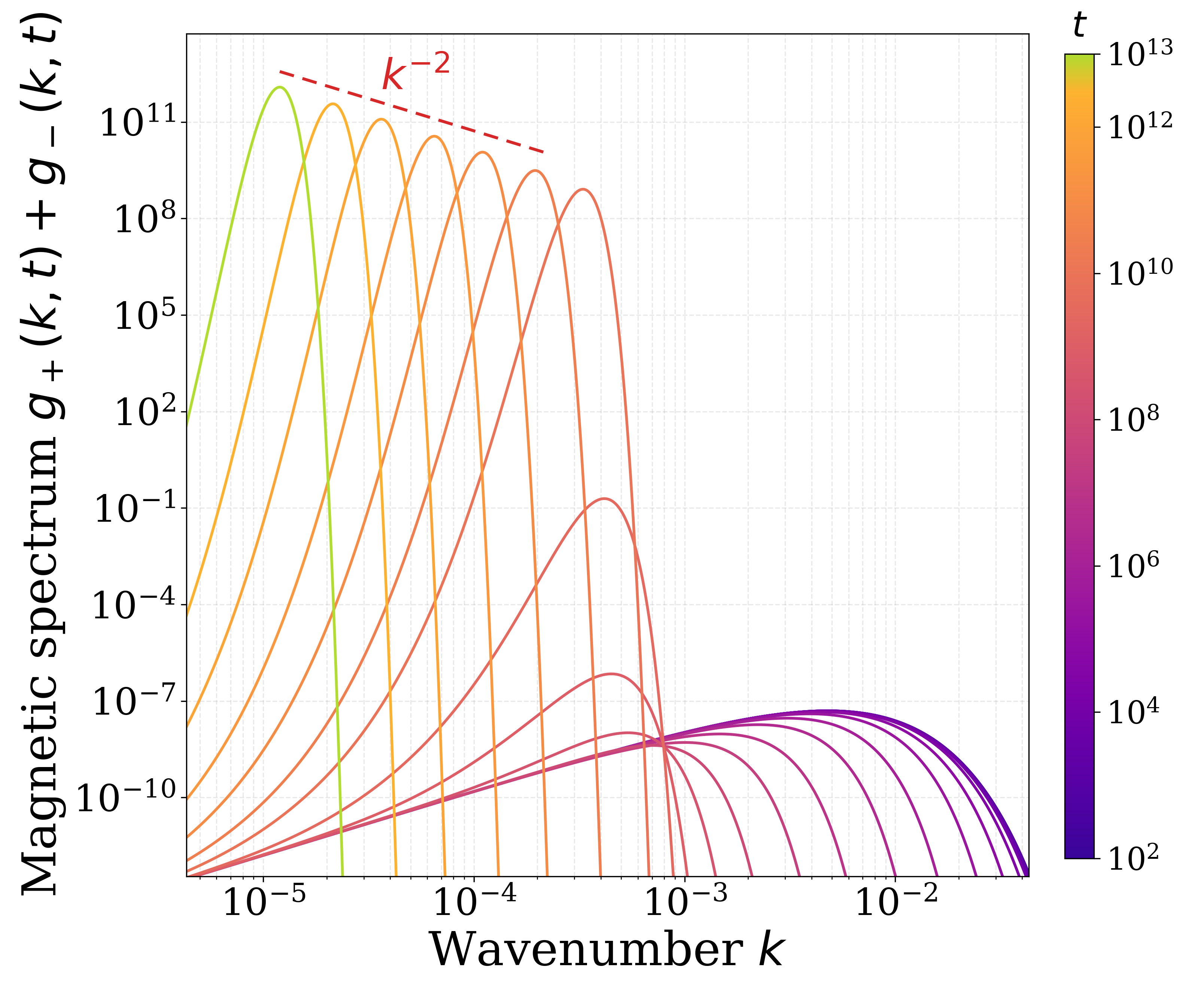}
    }
    \caption{Evolution of Hopfion-inspired type magnetic energy spectrum }
    \label{fig:hopfion_spectrum_evolution}
\end{subfigure}
\hfill
\begin{subfigure}[t]{0.49\textwidth}
    \centering
    \parbox[c][0.3\textheight][c]{\linewidth}{
        \centering
        \includegraphics[width=\linewidth,height=0.45\textheight,
        keepaspectratio]{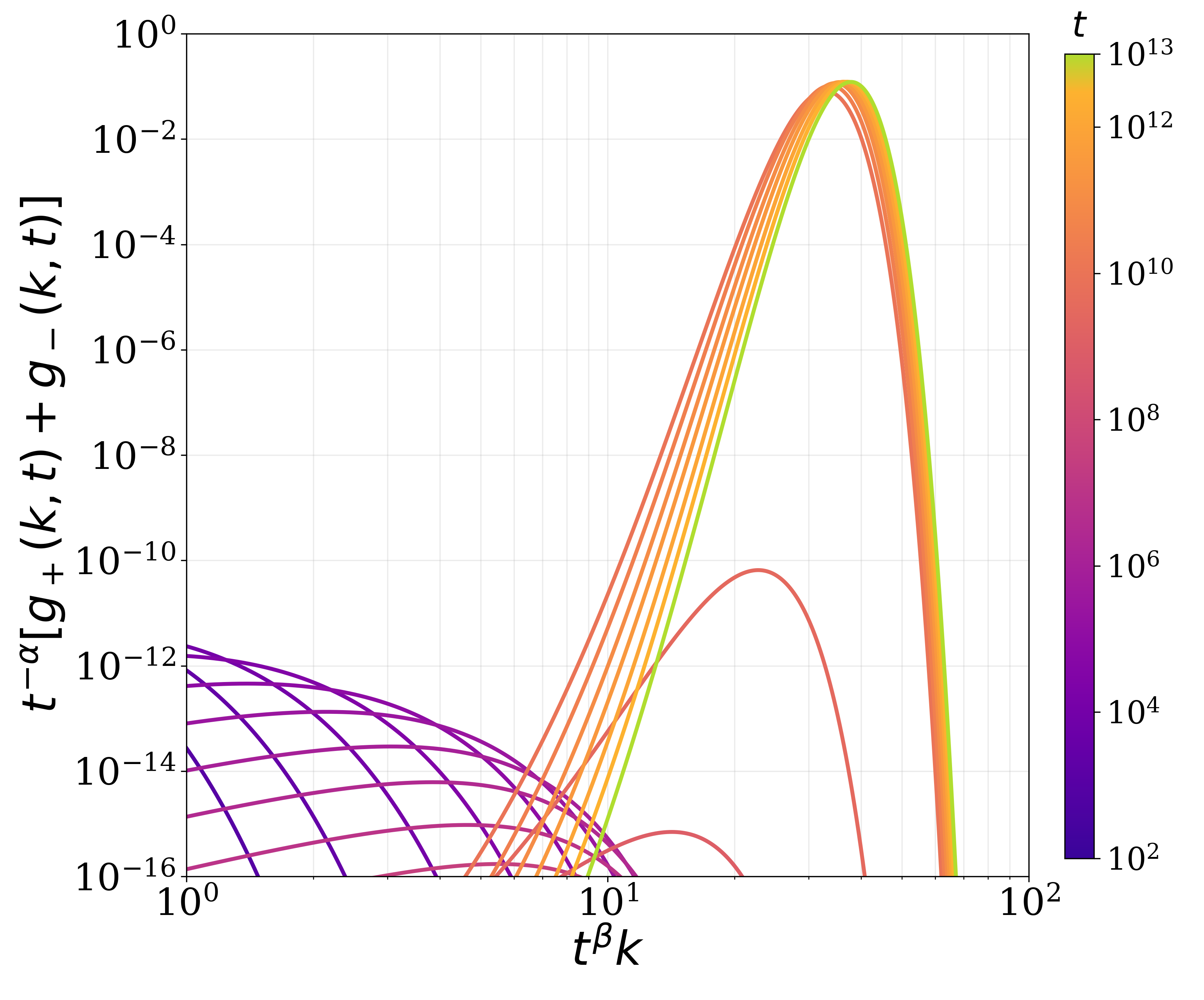}
    }
    \caption{Hopfion-inspired magnetic energy spectrum after rescaling}
    \label{fig:hopfion_large_k_scaled}
\end{subfigure}
\caption{Magnetic energy spectrum, with a rescaled one according to the scaling exponents of Eqs.~\eqref{eq:scalerel} and \eqref{eq:scalebeta},  at different times. They exhibit inverse transfer as well as the self-similarity of the evolution of the magnetic fields.}
\end{figure}

Figure~\ref{fig:hopfion_spectrum_evolution} shows the evolution of the magnetic energy spectrum, $g_+(k,t) + g_-(k,t)$.
We have confirmed that the spectrum is dominated by the positive helicity mode, $g_+(k,t)$, at later times, indicating that the magnetic field becomes nearly maximally helical.  
Initially, the magnetic field is damped, followed by the onset of the chiral instability.
After the growth of the instability, the spectrum exhibits inverse transfer, with the magnetic energy being transferred to lower wavenumbers. 
The envelope of the spectra approximately follows a $k^{-2}$ power law, consistent with our analytical estimates. 
Figure~\ref{fig:hopfion_large_k_scaled} shows the 
evolution of the magnetic energy spectrum rescaled according to Eqs.~\eqref{eq:scalerel} and \eqref{eq:scalebeta}.
The rescaled spectra approximately converge toward a universal curve at late times, confirming the self-similar evolution anticipated in our analytical arguments. 
The small deviation from exact self-similarity may be attributed to the logarithmic corrections to the scaling behavior discussed in Ref.~\cite{Xia:2016any}.
While the analytical arguments in the previous section determine the scaling exponents of the inverse transfer under the assumption of self-similarity, they do not guarantee that the system actually enters this regime following the chiral instability. 
Our numerical results demonstrate that the system indeed undergoes the sequence of evolutionary stages discussed in the previous section.

\begin{figure}[htbp]
    \centering

    \begin{subfigure}{0.46\textwidth}
        \centering
        \includegraphics[width=\linewidth]{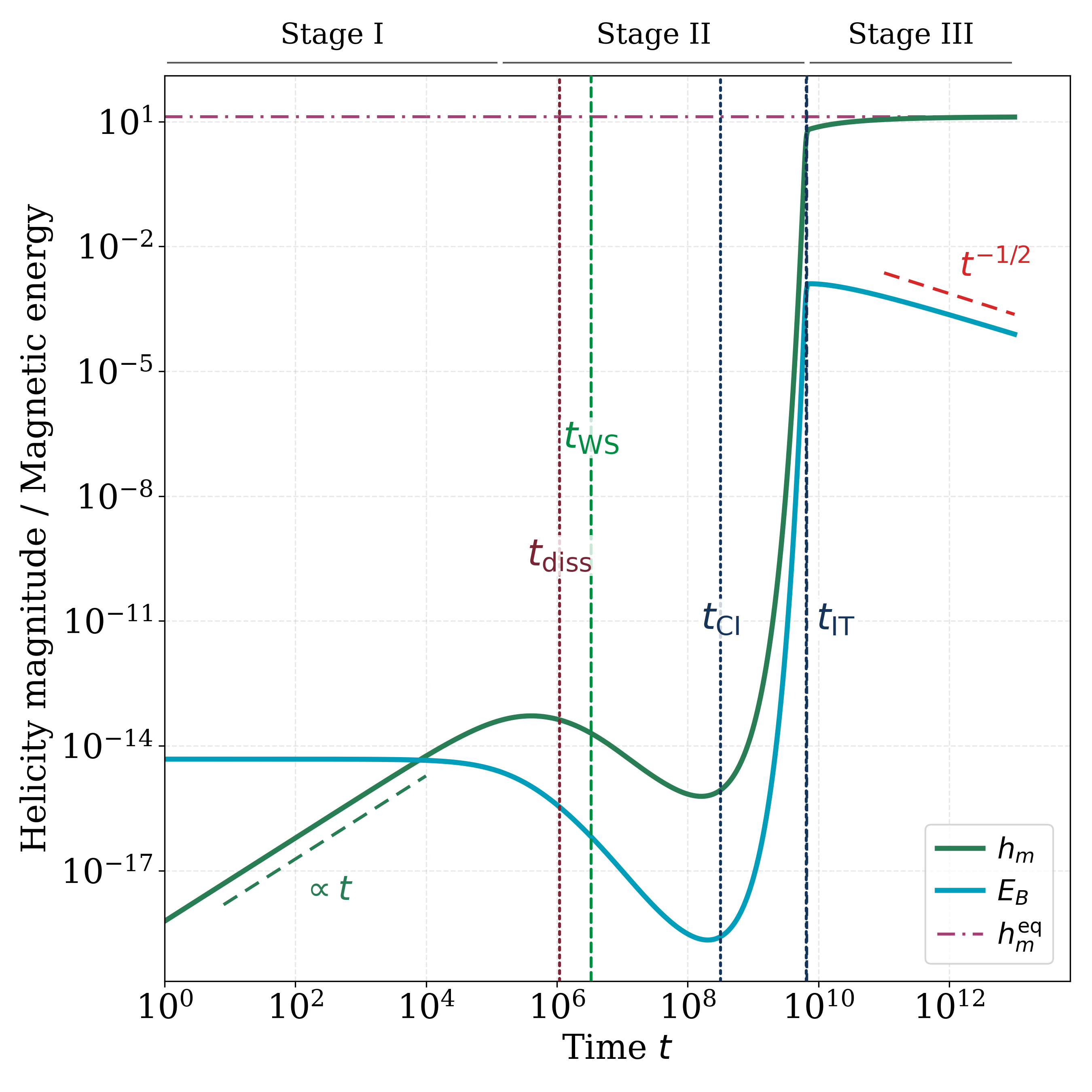}
        \caption{Evolution of magnetic field properties}
        \label{fig:MagneticEvolution}
    \end{subfigure}
    \hfill    
    \begin{subfigure}{0.46\textwidth}
        \centering
        \includegraphics[width=\linewidth]{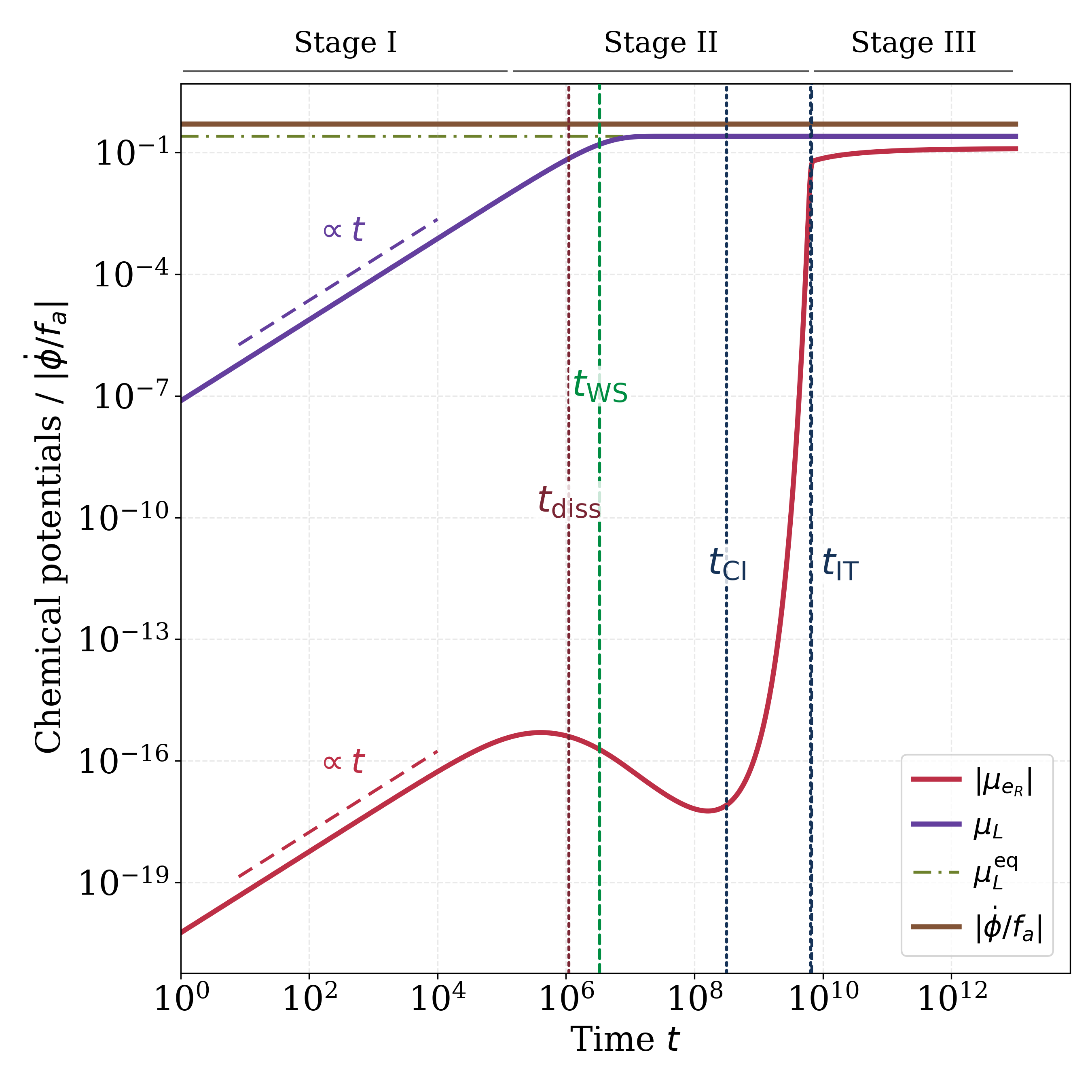}
        \caption{Evolution of fermion chemical potentials}
        \label{fig:FermionEvolution}
    \end{subfigure}

    \vspace{0.5cm}

     \begin{subfigure}{0.46\textwidth}
        \centering
        \includegraphics[width=\linewidth]{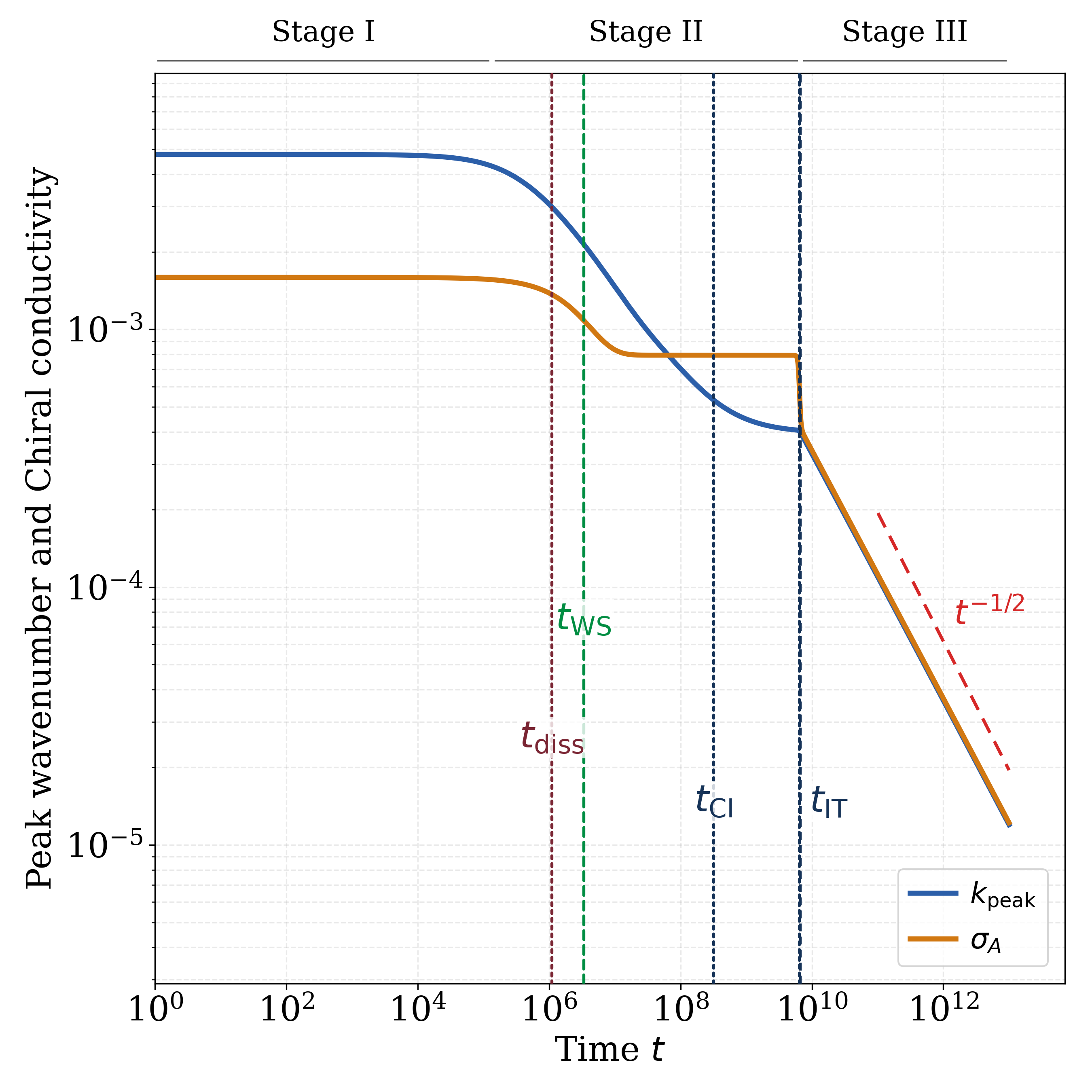}
        \caption{Evolution of $\sigma_A$ and $k_{\rm peak}$}
        \label{fig:SigmaEvolution}
    \end{subfigure}
    
    \caption{Numerical results of the evolution of the magnetic field properties, fermion chemical potentials as well as axion velocity, and chiral conductivity and peak wavenumber. The analytic estimates in Sec.~\ref{sec:AnalyticEstimates} at each stage well explain them. The transition from Stage II to III is also confirmed.} 

    \label{fig:hopfion_evolution}

\end{figure}

Let us also examine the time evolution of other properties of the system to compare with the analytic estimates in the previous section. 
Figure~\ref{fig:hopfion_evolution} shows the evolutions of magnetic energy and helicity (Fig.~\ref{fig:MagneticEvolution}), chemical potentials of the matter sector (Fig.~\ref{fig:FermionEvolution}), and the characteristic properties of the system (Fig.~\ref{fig:SigmaEvolution}). 
First, we can clearly see stages I-III anticipated in the previous section. 
While $t_\mathrm{diss}$ determines the time when the magnetic field starts to evolve both in energy density and peak scale, $t_\mathrm{CI}$ determines the time when the magnetic field starts the exponential growth. 
Stage III starts at $t_\mathrm{IT}$, some time after $t_\mathrm{CI}$.  
As shown in Eq.~\eqref{eq:TimeIT}, the ratio $t_\mathrm{IT}/t_\mathrm{CI}$ depends logarithmically on the ratio of the magnetic helicity at saturation to that at the onset of the instability.

Other properties of the evolution of the system are consistent with our analytic estimates. 
From Fig.~\ref{fig:MagneticEvolution}, we see that the magnetic helicity increases linearly during Stage I (green solid line). 
This growth is found to be consistent with Eq.~\eqref{eq:hmstage1}, up to the numerical coefficients.
The magnetic helicity once decreases at Stage II, 
because the magnetic diffusion is stronger than the chiral instability at the initial peak scale. 
Figure~\ref{fig:FermionEvolution} shows the linear growth of the chemical potentials at early times, consistent with Eqs.~\eqref{eq:muLstage1} and \eqref{eq:muerstage1}, 
once more, up to the numerical coefficients. 
While linear growth of $\mu_L$ continues until Stage II since it is dominated by the sphaleron process, independent of the magnetic field properties,
$\mu_{e_R}$ follows the evolution of magnetic helicity, 
since they are tightly coupled through Eq.~\eqref{eq:conshel}. 
${\dot \phi}$ does not show any visible changes, 
because the backreaction on the axion dynamics is small for $f_a \gg T$, as has been discussed.  
The chiral chemical potential $\mu_5$ approaches the analytic expectation (Eq.~\eqref{eq:mu5eq}). 
Figure~\ref{fig:SigmaEvolution} shows the $t^{-1/2}$ decay of the peak scale as well as the chiral magnetic conductivity, 
which is explained by our previous discussion, see Eq.~\eqref{eq:TimeEvoSigmaA}.

In summary, our numerical results strongly support the analytical arguments presented in the previous section. In particular, we confirm that the system evolves from the chiral instability to the self-similar inverse-transfer regime, as anticipated from previous studies such as Ref.~\cite{Hirono:2015rla}.
An important implication of this result is that the late-time magnetic helicity can be estimated analytically without explicitly solving the dynamical equations. In the regime $f_a \gg T$, the backreaction on the axion dynamics is negligible, and $\dot\phi$ remains approximately constant. 
The magnetic helicity then approaches the equilibrium value given by Eq.~\eqref{eq:hmeq}, provided that $2c_A \neq c_W$. Subsequently, the magnetic field undergoes self-similar inverse transfer with approximately conserved helicity, where both the peak wavenumber and the magnetic energy density decrease as $t^{-1/2}$.
These results may have interesting phenomenological implications.

\section{Application to cosmology} \label{sec:Cosmology}

In this section, we extend our study to cosmology, with the axiogenesis scenario~\cite{Co:2019wyp,Co:2022kul} in mind. 
Specifically, we consider a complex scalar field $\Phi$ that, in the expanding Universe, rolls down a Mexican-hat potential along a spiral trajectory and subsequently undergoes circular motion along the potential minimum.
The phase of the scalar field, $\theta \equiv \mathrm{arg}[\Phi]$, has a Chern-Simons coupling to the gauge fields, $\theta F_{\mu\nu} {\tilde F}^{\mu\nu}$ and $\theta \mathrm{Tr}[W_{\mu\nu} {\tilde W}^{\mu\nu}]$.

Let us first focus on the scalar field dynamics without taking into account the possible backreaction from gauge fields and fermions.  
Specifically, we consider the following action, 
\begin{equation}
    \mathcal{S}=\int \mathrm{d}^4 x \sqrt{-g} \left[g^{\mu\nu} \partial_\mu \Phi \partial_\nu \Phi^* - U(|\Phi|)\right], 
\end{equation}
with the background metric
\begin{equation}
\mathrm{d}s^2 = a^2 (\tau) (\mathrm{d}\tau^2  -\mathrm{d} {\bm x}^2).  
\end{equation}
The scalar potential $U(|\Phi|)$ is a Mexican-hat potential and has a global U(1) symmetry such that the U(1) charge is conserved
\begin{equation}
    \frac{\mathrm{d}}{\mathrm{d} \tau} \left[a^2(\tau) \frac{\mathrm{d} \theta}{\mathrm{d}\tau} \varphi^2\right] =0,\quad \text{with} \quad \varphi \equiv \sqrt{2} |\Phi|. \label{eq:consU1}
\end{equation}
Concretely, we consider the case where the potential is proportional to $|\Phi|^{2n}$ with $n$ being a positive integer at large field values. 
We suppose that the $\Phi$ field acquires angular momentum with nearly circular motion\footnote{In the thermal environment, an initial ellipticity would be damped to minimize the free energy~\cite{Co:2022kul}. } in field space from a mechanism similar to the Affleck-Dine mechanism~\cite{Affleck:1984fy,Dine:1995kz}. 
As follows from the virial theorem and energy conservation, a scalar field undergoing rapid rotation in such a potential has an equation of state as $w=(n-1)/(n+1)$~\cite{Turner:1983he,Boyle:2001du}
and hence the radial component of the $\Phi$ field, $\varphi$, decays as  $\varphi \propto a^{-3/(n+1)}$. 
From U(1) charge conservation (Eq.~\eqref{eq:consU1}), we find that 
the time derivative of the phase of the scalar field evolves as
\begin{equation}
    \frac{\mathrm{d} \theta}{\mathrm{d} \tau}  \propto a^{\frac{4-2n}{n+1}} = \left\{ \begin{array}{ll} a & \text{for} \quad n=1,  \\ \mathrm{const}. & \text{for} \quad n=2. \end{array}\right.
\end{equation}
On the other hand, once the radial component of the scalar field settles near the potential minimum with a non-zero $\varphi$, from Eq.~\eqref{eq:consU1} we obtain 
\begin{equation}
     \frac{\mathrm{d} \theta}{\mathrm{d} \tau}  \propto a^{-2}. 
\end{equation}

At high temperatures, the conformal invariance of the electromagnetic and fermion sectors allows us to absorb the effects of cosmic expansion into the definitions of the comoving variables as~\cite{Brandenburg:1996fc}
\begin{align}
   & {\bm E} \rightarrow \tilde{\boldsymbol{E}}=a^2\boldsymbol{E},
    \quad
    {\bm B} \rightarrow \tilde{\boldsymbol{B}}=a^2\boldsymbol{B},
    \quad
    \mu_i \rightarrow \tilde{\mu}_i=a\mu_i, \notag \\
   & T \rightarrow \tilde{T}=aT,
    \quad
    \sigma_{U(1)} \rightarrow \tilde{\sigma}_{U(1)}=a\sigma_{U(1)}, 
    \quad \Gamma_\mathrm{sph} \rightarrow  \tilde{\Gamma}_{\rm sph}=a^4\Gamma_{\rm sph}.
\end{align}
With the Chern-Simons coupling, 
\begin{equation}
    \mathcal{S}_\mathrm{CS} = \int \mathrm{d}^4 x \sqrt{-g} \left[\frac{c_A \alpha_1}{4 \pi} \theta F_{\mu\nu} {\tilde F}^{\mu\nu} + \frac{c_W \alpha_2}{4 \pi} \theta \mathrm{Tr} [W_{\mu\nu} {\tilde W}^{\mu\nu}]  \right],  
\end{equation}
the physical angular velocity $\mathrm{d}\theta/\mathrm{d} t$ enters the transport equations and the modified Maxwell equations in the same manner as chemical potentials. 
The comoving counterpart is then given by $a \mathrm{d} \theta/\mathrm{d} t = \mathrm{d} \theta/\mathrm{d} \tau$. 
The effect of the scalar field dynamics thus can be incorporated through the replacement 
\begin{equation}
    \frac{\dot \phi}{f_a} \rightarrow a \frac{\mathrm{d} \theta}{\mathrm{d} t} = \frac{\mathrm{d} \theta}{\mathrm{d} \tau}.  \label{eq:phitotheta}
\end{equation}

For $\varphi \gg T$ and $c_A, c_W = \mathcal{O}(1)$, the fraction of the scalar charge transferred to the gauge fields and fermions is expected to be of order $T^2/\varphi^2$, as can be inferred from the equilibrium values derived in Sec.~\ref{sec:model}.  We therefore neglect the backreaction on the scalar field dynamics. 
The transport equations as well as the
modified Maxwell equations retain their flat-space form as
\begin{align}
\partial_{\tau} \tilde{\mu}_L  & =\frac{\alpha_1}{4 \pi} \frac{Q_L^2}{\tilde{T}^2 / 6}\left\langle \widetilde{F_{\mu \nu} \tilde{F}^{\mu \nu}}\right\rangle- \frac{\tilde{\Gamma}_\mathrm{sph}}{2 g_L\tilde{T}^2 / 6}\left(\frac{2\tilde{\mu}_L}{\tilde{T}}+ \frac{c_W }{\tilde{T}}\frac{\mathrm{d} \theta}{\mathrm{d} \tau}\right), \label{eq:muLevoold_expansion}\\
\partial_{\tau}\tilde{\mu}_{e_R}& =- \frac{\alpha_1}{4 \pi} \frac{Q_{e_R}^2}{\tilde{T}^2 / 6}\left\langle \widetilde{F_{\mu \nu} \tilde{F}^{\mu \nu}}\right\rangle, \label{eq:muRevoold_expansion}\\
\partial_{\tau}\tilde{\boldsymbol{B}} & =\frac{1}{\tilde{\sigma}_{U(1)}}\left(\nabla^2 \tilde{\boldsymbol{B}}+\frac{\alpha_1}{\pi} \boldsymbol{\nabla} \times\left[\left(\tilde{\mu}_5-c_A \frac{\mathrm{d} \theta}{\mathrm{d} \tau} \right) \tilde{\boldsymbol{B}}\right]\right), \label{eq:Bevoold_expansion}
\end{align}
where
\begin{align}
 \tilde{\mu}_5 &= \sum_i \left(
    g_{e_R}Q_{e_{Ri}}^2\tilde{\mu}_{e_{R}}
    -
    g_L Q_{L_i}^2\tilde{\mu}{L} \right) = 2 \tilde{\mu}_{e_R}-\tilde{\mu}_L \label{eq:mu5defold_expansion}\\
\left\langle \widetilde{F_{\mu \nu} \tilde{F}^{\mu \nu}}\right\rangle & =\frac{-4}{\tilde{\sigma}_{U(1)}} \left( \left\langle \boldsymbol{\tilde{B}} \cdot \nabla \times \boldsymbol{\tilde{B}} \right\rangle -\frac{\alpha_1}{\pi}\left(\tilde{\mu_5}-c_A \frac{\mathrm{d} \theta}{\mathrm{d} \tau}\right) \left\langle \boldsymbol{\tilde{B}}^2 \right\rangle \right). \label{eq:averageCPold_expansion}
\end{align}
This means that the difference to the flat-spacetime case can be absorbed into the background dynamics of the axion field, 
which causes the chiral instability. 

As a concrete realization, let us consider the case of $n=2$ in the radiation-dominated Universe. 
We consider the situation in which the $\Phi$ field spirals down along the $|\Phi|^4$ potential until $\tau = \tau_c$ when it reaches the potential minimum to continue the circular motion. 
Namely, we take the following dynamics, 
\begin{equation}
    \frac{\mathrm{d} \theta}{\mathrm{d} \tau} = \left\{ \begin{array}{ll} \theta'_0 & \text{for} \quad \tau < \tau_c \\  \theta'_0 (\tau_c /\tau)^{2}  & \text{for} \quad \tau > \tau_c\end{array} \right.  , 
\end{equation}
where we have used $a \propto \tau$ in the radiation-dominated Universe.

Let us first study the system numerically. 
We make the evolution equations dimensionless by setting the comoving temperature ${\tilde T} = 1$ 
and adopt the same plasma parameters and most of the initial conditions as the flat-spacetime case in Sec.~\ref{sec:NumericalStudy}, with all quantities expressed in comoving variables and the axion velocity replaced according to Eq.~\eqref{eq:phitotheta}.
We denote the spectra of the comoving magnetic fields by $g_\pm(k,\tau)$ as in Sec.~\ref{sec:AnalyticEstimates}, where $k$ is the comoving wavenumber. 
We set  $\tau_c= 10^{10}$. 
For numerical convenience, we adopt a relatively  large initial  axion velocity, $\theta'_0 = -5\times10^4$, which allows us to follow the evolution of the system over an extended range of conformal time. We note that such a large axion velocity leads to fermion chemical potentials comparable to or even larger than the plasma temperature.  It also leads to a scalar field energy density comparable to or even larger than the radiation energy density. 
Furthermore, the characteristic wavenumber of the instability can exceed the range of validity of the magnetohydrodynamic approximation.
Nevertheless, we adopt this parameter choice to illustrate the qualitative behavior of the system in a prescribed axion background.
We have also confirmed that the qualitative features hold in the case with $\theta'_0 =-0.5$ and  $\tau_c= 10^{12}$.
Also for numerical convenience, instead of solving Eq.~\eqref{eq:muLevoold_expansion} we solve an evolution equation for
\begin{equation}
  \Delta_{\rm WS}
  \equiv \frac{2\widetilde\mu_L}{\widetilde T}
  +\frac{c_W}{\widetilde T}\,\frac{\partial \theta}{\partial \tau}, 
  \label{eq:expansion_numerical_bias}
\end{equation}
which would decay through the sphaleron process. 
We numerically obtain the time evolution of $\Delta_\mathrm{WS}$ and reconstruct ${\tilde \mu}_L$.

\begin{figure}[!htbp]
  \centering
  \begin{subfigure}[t]{0.487\linewidth}
    \centering
    \includegraphics[width=\linewidth]{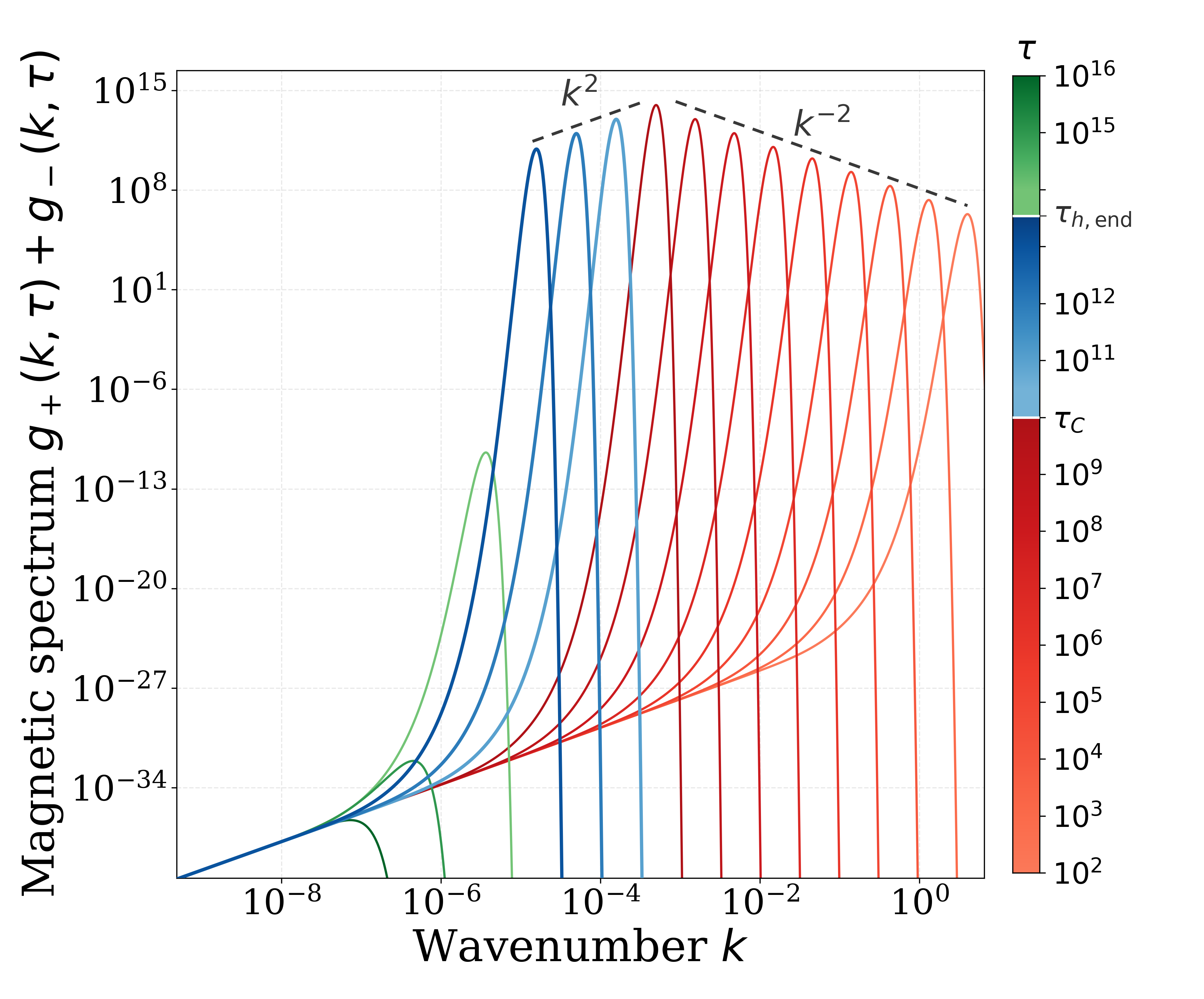}
    \caption{Evolution of magnetic energy spectrum.} 
    \label{fig:hopfion_spectrum_evolution_ep}
  \end{subfigure}\hfill
  \begin{subfigure}[t]{0.487\linewidth}
    \centering
    \includegraphics[width=\linewidth]{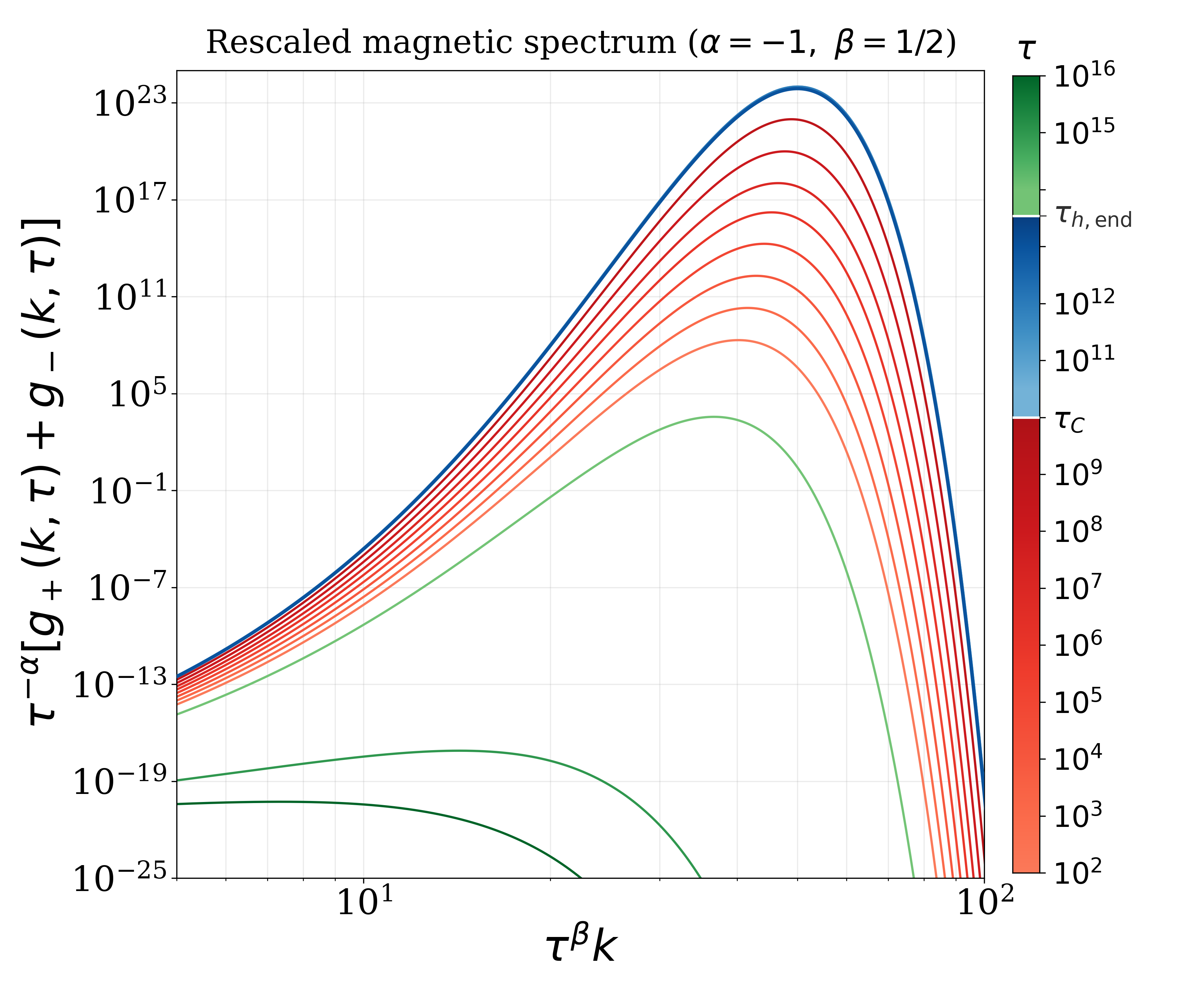}
    \caption{Evolution of the rescaled magnetic energy spectrum }
    \label{fig:hopfion_large_k_scaled_ep}
  \end{subfigure}
  \caption{Evolution of the comoving magnetic energy
  spectra at different conformal times. The left panel shows the inverse transfer of the magnetic fields, with the spectral envelope changing from  $k^{-2}$ to $k^2$ after $\tau_c$. 
  The right panel shows the spectra rescaled with the scaling exponents $(\alpha,\beta)=(-1,1/2)$. 
  The rescaled spectra approximately collapse onto a single curve during the gradual decay of magnetic helicity at $\tau_c<\tau<\tau_{h,\mathrm{end}}$.}
  \label{fig:expansion_spectra}
\end{figure}

Figure~\ref{fig:hopfion_spectrum_evolution_ep} shows the time evolution of the magnetic energy spectrum. 
We have confirmed that the magnetic energy is dominated by the positive-helicity mode, $g_+(k,\tau)$,  once the chiral instability develops.  
At $\tau<\tau_c$, the magnetic energy spectrum undergoes the inverse transfer with the same scaling laws with the envelope of the spectrum following a $k^{-2}$ power law, as in the flat-spacetime case. 
At $\tau > \tau_c$, the magnetic fields show a gradual decay, 
followed by a rapid decay. 
During the gradual decay, its envelope shows a $k^2$ power law, 
which suggests that self-similar evolution continues during that period,
but with different scaling exponents. 
Figure~\ref{fig:hopfion_large_k_scaled_ep} shows the time evolution of the rescaled magnetic energy spectra, $\tau^{-\alpha} (g_+(k,\tau)+g_-(k,\tau))$
as a function of $\tau^\beta k$, with the scaling exponents, $(\alpha,\beta)=(-1,1/2)$. 
This means that the magnetic spectrum has a scaling property, as in Eq.~\eqref{eq:ScalingEq}, 
\begin{equation}
    g(k,\tau) \simeq g_+(k,\tau) \sim \tau^\alpha {\tilde g}(\tau^\beta k), \quad \text{with}\quad (\alpha,\beta)=(-1,1/2). 
\end{equation}
It follows that the peak wavenumber would evolve as
\begin{equation}
    k_\mathrm{peak} \propto \tau^{-\beta} =\tau^{-1/2}
\end{equation}
and the magnetic helicity would decay as
\begin{equation}
    {\tilde h}_\mathrm{m} \propto \tau^{\alpha-2\beta} = \tau^{-2}. 
\end{equation}
Since the energy density of magnetic fields is evaluated as ${\tilde E}_B \sim k_\mathrm{peak}^3 g_+(k_\mathrm{peak},\tau)$ (Eq.~\eqref{eq:magneticenergy}), 
it would also decay as
\begin{equation}
    {\tilde E}_B \propto \tau^{\alpha-3 \beta} = \tau^{-5/2}.
\end{equation}

\begin{figure}[htbp]
    \centering

    \begin{subfigure}{0.46\textwidth}
        \centering
        \includegraphics[width=\linewidth]{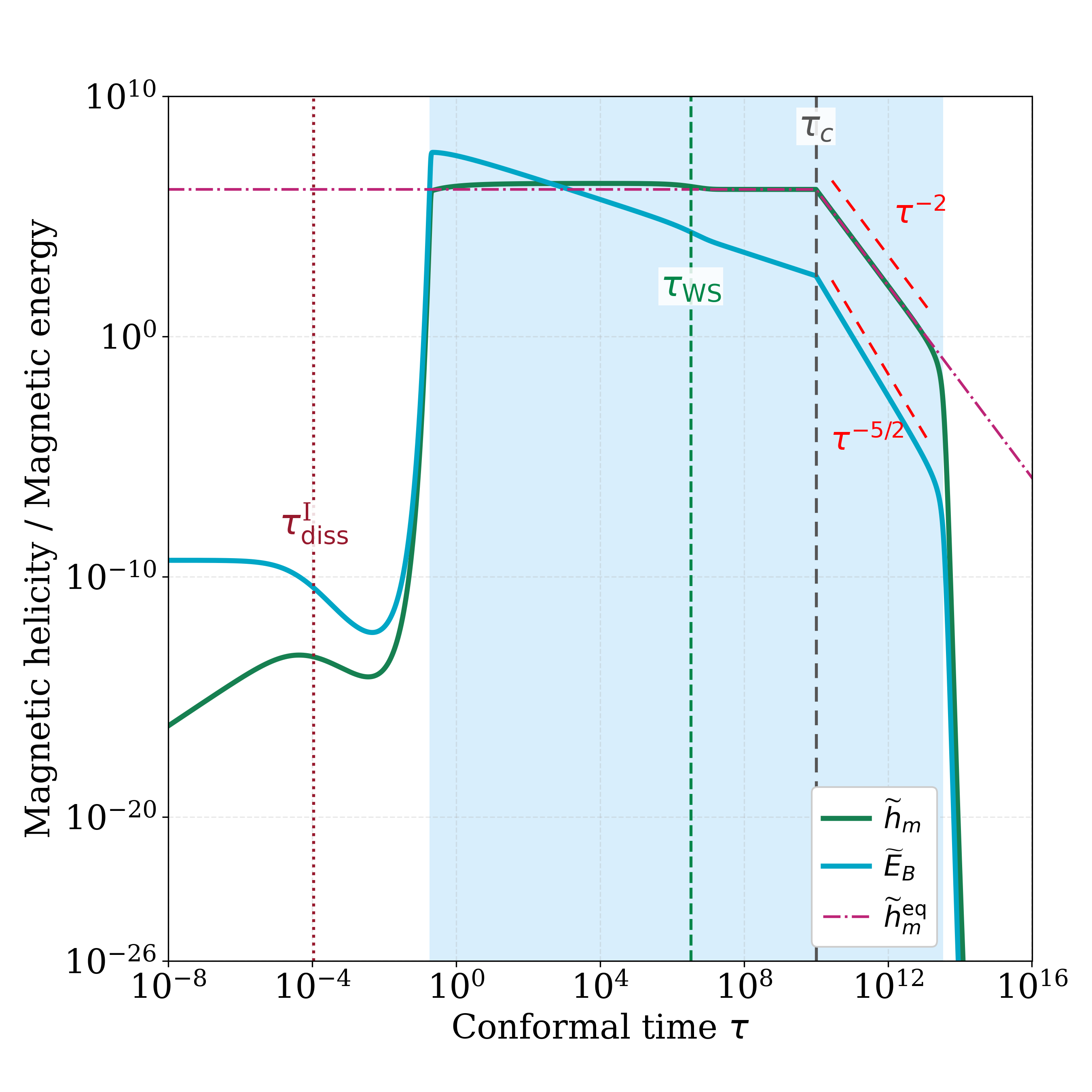}
        \caption{Evolution of magnetic field properties}
        \label{fig:MagneticEvolution_ep}
    \end{subfigure}
    \hfill    
    \begin{subfigure}{0.46\textwidth}
        \centering
        \includegraphics[width=\linewidth]{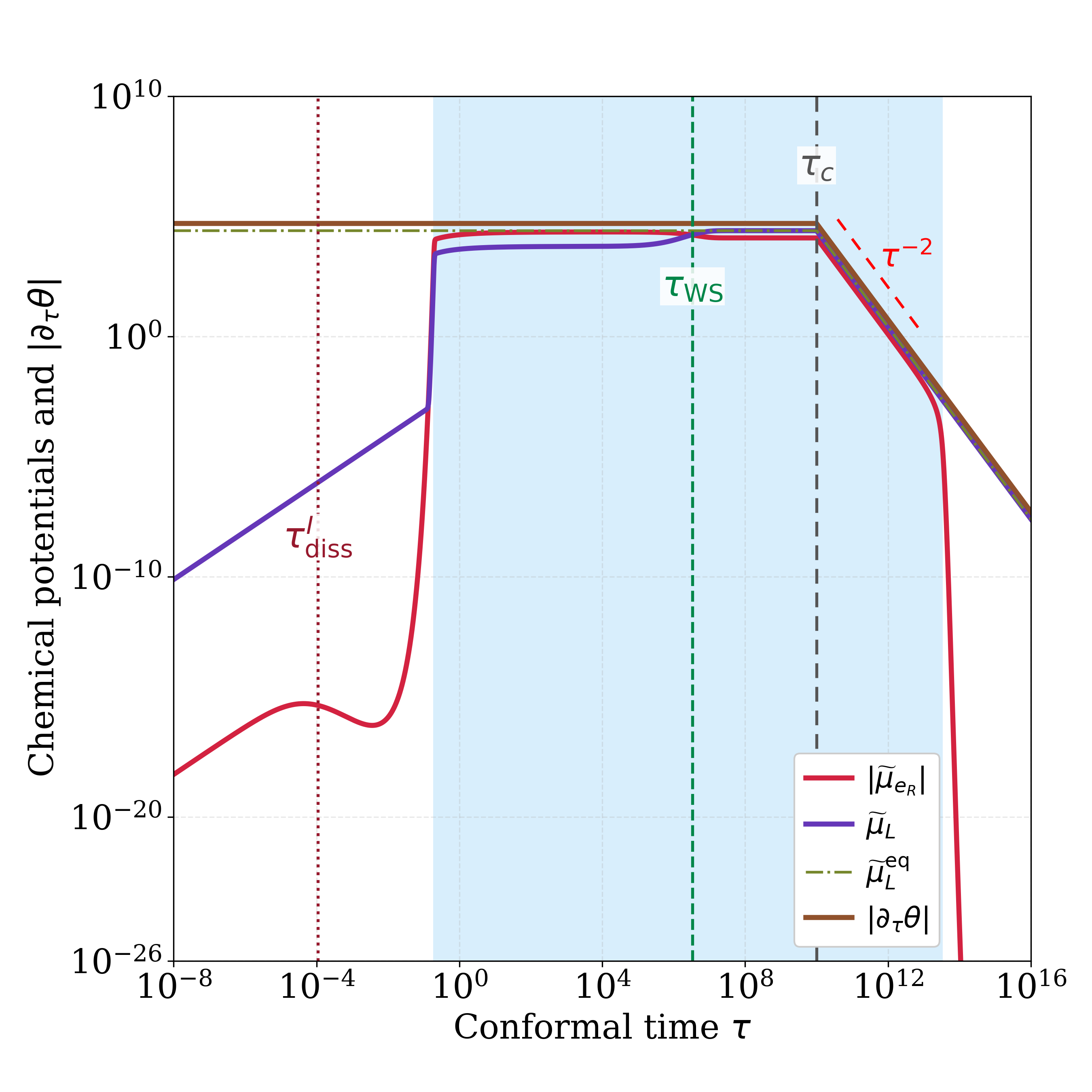}
        \caption{Evolution of fermion chemical potentials}
        \label{fig:FermionEvolution_ep}
    \end{subfigure}

    \vspace{0.5cm}

     \begin{subfigure}{0.46\textwidth}
        \centering
        \includegraphics[width=\linewidth]{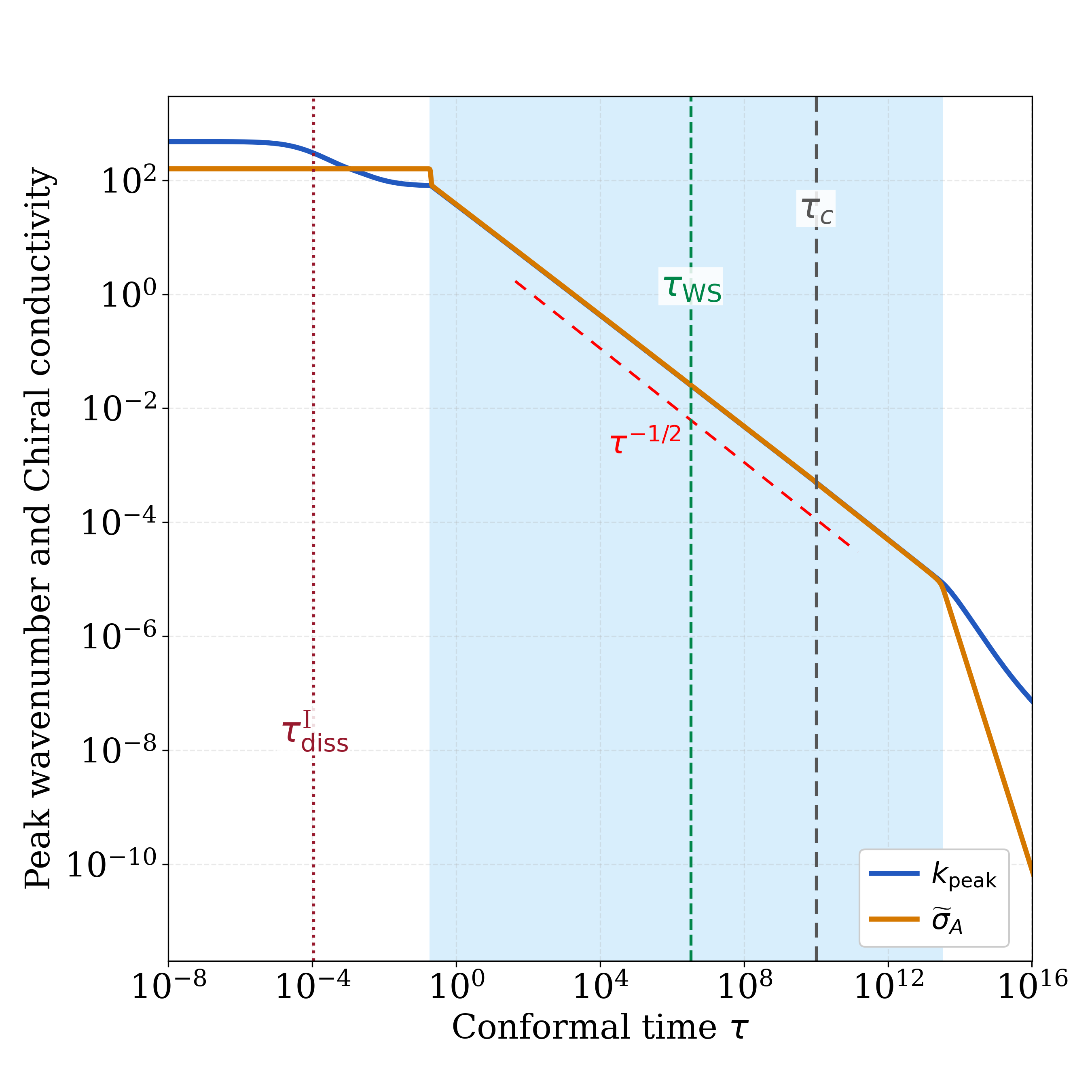}
        \caption{Evolution of $\sigma_A$ and $k_{\rm peak}$}
        \label{fig:SigmaEvolution_ep}
    \end{subfigure}
    
    \caption{Numerical results of the evolution of the comoving quantities for $\tau_c=10^{10}$. Blue shading marks the interval in which $\tau>\tau_h$. The green and gray vertical lines indicate $\tau_{\mathrm{WS}}$ and $\tau_c$, respectively. }
    
\label{fig:expansion_histories}

\end{figure}

Figure~\ref{fig:expansion_histories} shows the time evolution of 
the characteristic quantities, similar to Fig.~\ref{fig:hopfion_evolution}. 
The large initial value of $\partial_\tau \theta$ and hence $|{\tilde \sigma}_A|$ makes the instability time short, 
but other properties at $\tau<\tau_c$ are consistent with 
the numerical and analytical estimates for the flat-space case. 
For $\tau>\tau_c$, we find the differences in the evolution of these quantities. 
Figures~\ref{fig:MagneticEvolution_ep} and \ref{fig:SigmaEvolution_ep} 
show that ${\tilde h}_\mathrm{m} \propto \tau^{-2}, {\tilde E}_B\propto \tau^{-5/2}$, and $k_\mathrm{peak} \propto \tau^{-1/2}$, 
which are consistent with the argument in the above. 
We also find that the chemical potentials of the fermions decay as ${\tilde \mu}_i \propto \tau^{-2}$, following the decay of $\partial_\tau \theta$, in Fig.~\ref{fig:FermionEvolution_ep}. 
$|{\tilde \sigma}_A|$ also decays as $|{\tilde \sigma}_A| \propto \tau^{-1/2}$ as found in Fig.~\ref{fig:SigmaEvolution_ep}.

These tracking behaviors of the characteristic properties can be analytically understood as follows. 
First, as in flat spacetime, 
$\Delta_\mathrm{WS}$ quickly vanishes at $\tau > \tau_\mathrm{WS}$, 
which explains 
\begin{equation}
    {\tilde \mu}_L \simeq {\tilde \mu}_L^\mathrm{eq} =  - \frac{c_W}{2} \frac{\partial \theta}{\partial \tau} \propto \tau^{-2}. 
\end{equation}
The modified conservation law of the right-handed
electron chirality (Eq.~\eqref{eq:conshel}) still holds such that 
${\tilde \mu}_{e_R} = -(3 \alpha_1 Q_{e_R}^2/\pi {\tilde T}^2) {\tilde h}_\mathrm{m}$ in the absence of the initial net chirality. 
For a sharply peaked spectrum, we approximate
\begin{align}
    \frac{\partial {\tilde h}_\mathrm{m}}{\partial \tau} &= \frac{1}{2}  \left\langle \widetilde{F_{\mu \nu} \tilde{F}^{\mu \nu}}\right\rangle   \notag \\
    &\simeq   -\frac{2}{{\tilde \sigma}_{U(1)}} (k_\mathrm{peak}^2 - {\tilde \sigma}_A k_\mathrm{peak}){\tilde h}_\mathrm{m} \notag \\
    &\simeq -\frac{2}{{\tilde \sigma}_{U(1)}} \left( k_\mathrm{peak}^2 
    {\tilde h}_\mathrm{m}+\frac{6 \alpha_1^2  Q_{e_R}^2 k_\mathrm{peak} {\tilde h}_\mathrm{m}}{\pi^2 {\tilde T}^2} \left( {\tilde h}_\mathrm{m}- \left(\frac{c_W}{2}-c_A \right) \frac{\pi {\tilde T}^2}{6 \alpha_1 Q_{e_R}^2}\frac{\partial \theta}{\partial \tau} \right) \right) \notag \\
    &= - \frac{{\tilde h}_\mathrm{m}}{\tau_\mathrm{diss}} - \frac{{\tilde h}_\mathrm{m} - {\tilde h}_\mathrm{m}^\mathrm{eq}}{\tau_h},  \label{eq:phm_ep}
\end{align}
where 
\begin{align}
    &{\tilde \sigma}_A = \frac{\alpha_1}{\pi} \left({\tilde \mu}_5 - c_A \frac{\partial \theta}{\partial \tau} \right), \quad \tau_h \equiv \frac{\pi^2 {\tilde \sigma}_{U(1)} {\tilde T}^2}{12 \alpha_1^2  Q_{e_R}^2 k_\mathrm{peak} {\tilde h}_\mathrm{m}}, \quad \tau_\mathrm{diss} \equiv \frac{{\tilde \sigma}_{U(1)}}{2 k_\mathrm{peak}^2}, \\
    &{\tilde h}_\mathrm{m}^\mathrm{eq} \equiv \left(\frac{c_W}{2}-c_A \right) \frac{\pi {\tilde T}^2}{6 \alpha_1 Q_{e_R}^2}\frac{\partial \theta}{\partial \tau}, \label{eq:htildeeq}
\end{align}
and we have used 
\begin{equation}
    {\tilde \mu}_5 \simeq -\frac{6 \alpha_1 Q_{e_R}^2}{\pi {\tilde T}^2} {\tilde h}_\mathrm{m}+ \frac{c_W}{2} \frac{\partial \theta}{\partial \tau}. 
\end{equation}
If the condition
\begin{equation}
    \tau_h  \ll  \tau_\mathrm{diss}, \tau \label{eq:cikeepcond}
\end{equation}
is satisfied, the second term of Eq.~\eqref{eq:phm_ep} 
forces the helicity to track
\begin{equation}
    {\tilde h}_\mathrm{m} \simeq {\tilde h}_\mathrm{m}^\mathrm{eq} 
\end{equation}
which explains ${\tilde h}_\mathrm{m}, {\tilde \mu}_{e_R} \propto \tau^{-2}$.

The evolution of the mode function can still be described by Eq.~\eqref{eq:FormalSolg} with Eq.~\eqref{eq:theta} in terms of comoving quantities. 
Following the same argument as in Sec.~\ref{sec:AnalSelfSimilar}, we find that self-similar evolution requires $\beta=1/2$, with $k_\mathrm{peak}, |{\tilde \sigma}_A| \propto \tau^{-1/2}$.
Together with ${\tilde h}_\mathrm{m} \propto \tau^{-2}$ this gives $\alpha=2 \beta-2 = -1$, 
in agreement with our numerical results. 
Since ${\tilde E}_B \simeq k_\mathrm{peak} {\tilde h}_\mathrm{m}/2$, ${\tilde E}_B \propto \tau^{-5/2}$ follows.

The stability of this equilibrium can be understood from the feedback between
the magnetic helicity and the right-handed fermion asymmetry. At fixed axion
velocity and weak sphaleron bias, a decrease in $\widetilde h_m$ due to Ohmic
dissipation increases $\widetilde\mu_{e_R}$, thereby enhancing the chiral
magnetic conductivity, ${\tilde \sigma}_A$. 
This promotes the growth of the
positive-helicity mode and compensates for the loss of magnetic helicity.
Conversely, an increase in $\widetilde h_m$ suppresses the chiral induction,
allowing Ohmic dissipation to dominate. This feedback drives the magnetic
helicity toward its instantaneous equilibrium value. 

These arguments rely on the condition given in Eq.~\eqref{eq:cikeepcond}. 
Note that $\tau_\mathrm{diss} \sim \tau$ at the onset of the chiral instability.
Since $k_\mathrm{peak}\propto \tau^{-1/2}$, this relation continues to hold 
during the self-similar evolution. 
On the other hand,  $\tau_h$ grows more rapidly as $\tau_h \propto \tau^{5/2}$. 
Consequently, the condition Eq.~\eqref{eq:cikeepcond} is eventually violated, 
and the magnetic helicity can no longer efficiently track its instantaneous equilibrium value. 
In Fig.~\ref{fig:expansion_histories}, 
we shade in blue the interval in which $\tau>\tau_h$, as an approximate criterion for Eq.~\eqref{eq:cikeepcond}. 
We find that the magnetic fields and the right-handed fermion
asymmetry decay rapidly around the end of this interval, $\tau=\tau_{h,\mathrm{end}}$, in agreement with our analytical
expectations.\footnote{More precisely, $\tau_\mathrm{diss} \simeq 0.01 \tau$ in our numerical results. 
Once $\tau_h>\tau_\mathrm{diss}$, 
Ohmic dissipation becomes important, and the magnetic helicity begins to deviate significantly from its instantaneous equilibrium value ${\tilde h}_\mathrm{m}^\mathrm{eq}$ defined in Eq.~\eqref{eq:htildeeq}. 
The resulting rapid decay of magnetic helicity further accelerates
the growth of $\tau_h$, so that the times at which
$\tau_h=\tau_\mathrm{diss}$ and $\tau_h=\tau$ differ only by
a factor of approximately $1.8$.}

It has been argued that in the absence of the plasma velocity, 
magnetic helicity and chirality would decay exponentially if the total chirality is zero~\cite{Domcke:2018eki,Domcke:2019mnd,Co:2022kul,Brandenburg:2023rul,Brandenburg:2023aco}.
An interesting feature of the present system is that the decreasing but nonvanishing axion velocity continuously shifts the equilibrium value of the magnetic helicity. 
As a result, the magnetic fields undergo a self-similar inverse transfer accompanied by a power-law decay of the magnetic helicity over an extended period, even in the absence of plasma motion.

\section{Discussion and conclusions}
\label{sec:Discussion}

In this work, we have investigated the coupled evolution of an axion field, magnetic fields, and fermion asymmetries in both a static plasma and a radiation-dominated expanding Universe. In particular, we have studied how the interplay between axion dynamics and fermion asymmetries affects the generation of helical magnetic fields and their subsequent self-similar inverse transfer.
To capture the essential features of the Standard Model plasma relevant to our study, we have considered a model in which the axion interacts with
both the U(1) and SU(2) gauge sectors through Chern--Simons couplings. 
We have explicitly followed the evolution of the  U(1) magnetic field,
two fermion chemical potentials, $\mu_L$ and $\mu_{e_R}$, and the axion field. 
The effects of SU(2) gauge fields are incorporated through the electroweak sphaleron process,  which is biased by the axion velocity. Both the fermion chiral asymmetry and the axion velocity affect the evolution of the magnetic field through the chiral magnetic conductivity $\sigma_A$.

We have first investigated the evolution of the system driven by a rolling axion in a static plasma. The rolling axion induces a nonvanishing chiral magnetic conductivity, triggering the chiral instability and leading to the amplification of a helical magnetic field. As the magnetic helicity grows, the fermion asymmetries generated through the chiral anomaly modify the chiral magnetic conductivity and eventually suppress the instability. Using the conservation laws of the coupled system and the weak sphaleron equilibrium condition, we have obtained an analytical estimate of the late-time magnetic helicity after the saturation of the instability, which is consistent with our numerical results.

We have found numerically that  the system subsequently enters a self-similar inverse-transfer regime with approximately conserved magnetic helicity and scaling exponents close to $(\alpha, \beta) = (1,1/2)$. 
A similar evolution has been found in the absence of an axion background, starting from an initial chiral imbalance~\cite{Hirono:2015rla}. Both the peak wavenumber of the magnetic spectrum and the magnitude of the chiral magnetic conductivity decrease approximately as $k_{\rm peak}\simeq|\sigma_A|\propto t^{-1/2}$.These results are consistent with our analytical predictions based on self-similarity and the approximate conservation of magnetic helicity. We have also confirmed that the backreaction on the axion dynamics during the chiral instability and the subsequent self-similar evolution of magnetic fields is negligible for $T\ll f_a$ and anomaly coefficients of order unity. 
In particular, the generation of fermion asymmetries allows the instability to saturate while the axion velocity remains nearly unchanged. 
This is an important difference from the case without chiral fermions.

We have extended our analysis to an expanding Universe.
Specifically, we consider the case in which the conformal axion velocity remains constant initially and subsequently decreases as $\tau^{-2}$, 
while neglecting the backreaction on the axion dynamics from the magnetic fields and chiral fermions. This mimics the evolution of a rotating complex scalar field in a Mexican-hat potential that is quartic at large field values, as considered in the context if axiogenesis~\cite{Co:2019wyp} and kinetic misalignment~\cite{Co:2019jts}.
Although the evolution equations for the magnetic fields and fermion asymmetries retain their flat-spacetime form when expressed in terms of comoving quantities, the time dependence of the axion velocity significantly modifies the evolution of the magnetic helicity. 
We have found that the comoving magnetic helicity tracks its instantaneous equilibrium value, which is proportional to the conformal axion velocity, and hence decreases as ${\tilde h}_\mathrm{m} \propto \tau^{-2}$. 
This tracking behavior originates from the feedback between magnetic helicity and fermion asymmetries, as can be understood analytically from Eq.~\eqref{eq:phm_ep}. 
Interestingly, the magnetic spectrum continues to exhibit self-similar inverse transfer even during this decay.
The peak wavenumber retains its characteristic scaling, $\beta=1/2$, namely, $k_{\rm peak}\propto\tau^{-1/2}$, while the scaling exponent of the spectral amplitude changes from $\alpha=1$ to $\alpha=-1$, consistent with the scaling relation $\alpha-2\beta=-2$. 
During this regime, the magnetic relaxation time grows as $\tau_h \propto \tau^{5/2}$, 
eventually becoming comparable to the characteristic timescale of the evolution of the system.
The magnetic helicity then ceases to track its instantaneous equilibrium value and decays rapidly.

Our results suggest that the approximate conservation of magnetic helicity is not a necessary condition for self-similar inverse transfer in this system. The dynamics of the axion background can significantly affect the evolution of the magnetic field strength while preserving the characteristic growth of its coherence length over an extended period. 
These findings may have important implications for the evolution of primordial magnetic fields generated through axion-induced chiral instability, 
which can lead to the generation of a baryon asymmetry and a stochastic gravitational wave background.
It would also be interesting to explore possible applications of our study to condensed matter systems such as Weyl semimetals, where an effective source analogous to a rolling axion may coexist with chiral fermions~\cite{Wang:2012bgb,Cortijo:2016wnf,Amitani:2022pmu}.

To make more realistic cosmological predictions, 
some of the approximations in the present study should be relaxed.
In particular, in the context of axiogenesis, it has been argued in Ref.~\cite{Co:2022kul} that the magnetic helicity generated by the chiral instability can be approximately conserved even as the axion velocity decreases, provided that a turbulent inverse cascade develops in the plasma. 
Our analysis, in which plasma motion is neglected, demonstrates that the inverse transfer driven by the chiral anomaly alone does not necessarily ensure the survival of the generated magnetic helicity.
It would therefore be interesting to investigate how the inclusion of plasma motion modifies the evolution of the magnetic helicity found in the present study.
In this regard, it is worth noting that a power-law decay of magnetic helicity has been found even in a turbulent chiral plasma with vanishing total chirality~\cite{Brandenburg:2023aco,Brandenburg:2023rul}. 
This raises the possibility that magnetic helicity may undergo a non-negligible decay even in the presence of turbulence in the present system.
Direct numerical simulations of chiral magnetohydrodynamics with axion motion would also allow us to take into account the spatial 
dependence of axions and fermion chemical potentials. 
These investigations are left for future study.

\acknowledgments

K.K.~thanks Raymond T. Co and Keisuke Harigaya for valuable discussions and suggestions at an early stage of this work.
The work of K.K.~was supported by the National Natural Science Foundation of China (NSFC) under Grant No.~W2532007 and 12547104, and by JSPS KAKENHI Grant-in-Aid for Challenging Research (Exploratory) JP23K17687. 
The authors acknowledge the use of ChatGPT (OpenAI) for assistance with literature searches, discussions of theoretical aspects of this work, cross-checks of analytical calculations, the development of numerical methods and codes, and the preparation and editing of the manuscript. 
The authors take full responsibility for the scientific content of this work.

\bibliographystyle{utphys}
\bibliography{reference}

@article{Domcke:2020kcp,
    author = "Domcke, Valerie and Ema, Yohei and Mukaida, Kyohei and Yamada, Masaki",
    title = "{Spontaneous Baryogenesis from Axions with Generic Couplings}",
    eprint = "2006.03148",
    archivePrefix = "arXiv",
    primaryClass = "hep-ph",
    reportNumber = "DESY 20-100, DESY-20-100, CERN-TH-2020-088, TU-1102",
    doi = "10.1007/JHEP08(2020)096",
    journal = "JHEP",
    volume = "08",
    pages = "096",
    year = "2020"
}

@article{Arnold:2000dr,
    author = "Arnold, Peter Brockway and Moore, Guy D. and Yaffe, Laurence G.",
    title = "{Transport coefficients in high temperature gauge theories. 1. Leading log results}",
    eprint = "hep-ph/0010177",
    archivePrefix = "arXiv",
    reportNumber = "UW-PT-00-15",
    doi = "10.1088/1126-6708/2000/11/001",
    journal = "JHEP",
    volume = "11",
    pages = "001",
    year = "2000"
}

@article{Hirono:2015rla,
    author = "Hirono, Yuji and Kharzeev, Dmitri and Yin, Yi",
    title = "{Self-similar inverse cascade of magnetic helicity driven by the chiral anomaly}",
    eprint = "1509.07790",
    archivePrefix = "arXiv",
    primaryClass = "hep-th",
    doi = "10.1103/PhysRevD.92.125031",
    journal = "Phys. Rev. D",
    volume = "92",
    number = "12",
    pages = "125031",
    year = "2015"
}

@article{Adler:1969gk,
    author = "Adler, Stephen L.",
    title = "{Axial vector vertex in spinor electrodynamics}",
    doi = "10.1103/PhysRev.177.2426",
    journal = "Phys. Rev.",
    volume = "177",
    pages = "2426--2438",
    year = "1969"
}

@article{Bell:1969ts,
    author = "Bell, J. S. and Jackiw, R.",
    title = "{A PCAC puzzle: $\pi^0 \to \gamma \gamma$ in the $\sigma$ model}",
    doi = "10.1007/BF02823296",
    journal = "Nuovo Cim. A",
    volume = "60",
    pages = "47--61",
    year = "1969"
}

@article{Manton:1983nd,
    author = "Manton, N. S.",
    title = "{Topology in the Weinberg-Salam Theory}",
    reportNumber = "NSF-ITP-83-64",
    doi = "10.1103/PhysRevD.28.2019",
    journal = "Phys. Rev. D",
    volume = "28",
    pages = "2019",
    year = "1983"
}

@article{Klinkhamer:1984di,
    author = "Klinkhamer, Frans R. and Manton, N. S.",
    title = "{A Saddle Point Solution in the Weinberg-Salam Theory}",
    reportNumber = "NSF-ITP-84-57",
    doi = "10.1103/PhysRevD.30.2212",
    journal = "Phys. Rev. D",
    volume = "30",
    pages = "2212",
    year = "1984"
}

@article{Kuzmin:1985mm,
    author = "Kuzmin, V. A. and Rubakov, V. A. and Shaposhnikov, M. E.",
    title = "{On the Anomalous Electroweak Baryon Number Nonconservation in the Early Universe}",
    reportNumber = "IC/85/8",
    doi = "10.1016/0370-2693(85)91028-7",
    journal = "Phys. Lett. B",
    volume = "155",
    pages = "36",
    year = "1985"
}

@article{Arnold:1987mh,
    author = "Arnold, Peter Brockway and McLerran, Larry D.",
    title = "{Sphalerons, Small Fluctuations and Baryon Number Violation in Electroweak Theory}",
    reportNumber = "FERMILAB-PUB-87-034-T",
    doi = "10.1103/PhysRevD.36.581",
    journal = "Phys. Rev. D",
    volume = "36",
    pages = "581",
    year = "1987"
}

@article{Arnold:1996dy,
    author = "Arnold, Peter Brockway and Son, Dam and Yaffe, Laurence G.",
    title = "{The Hot baryon violation rate is O (alpha-w**5 T**4)}",
    eprint = "hep-ph/9609481",
    archivePrefix = "arXiv",
    reportNumber = "UW-PT-96-19",
    doi = "10.1103/PhysRevD.55.6264",
    journal = "Phys. Rev. D",
    volume = "55",
    pages = "6264--6273",
    year = "1997"
}

@article{Vilenkin:1980fu,
    author = "Vilenkin, A.",
    title = "{EQUILIBRIUM PARITY VIOLATING CURRENT IN A MAGNETIC FIELD}",
    doi = "10.1103/PhysRevD.22.3080",
    journal = "Phys. Rev. D",
    volume = "22",
    pages = "3080--3084",
    year = "1980"
}

@article{Fukushima:2008xe,
    author = "Fukushima, Kenji and Kharzeev, Dmitri E. and Warringa, Harmen J.",
    title = "{The Chiral Magnetic Effect}",
    eprint = "0808.3382",
    archivePrefix = "arXiv",
    primaryClass = "hep-ph",
    doi = "10. 1103/PhysRevD.78.074033",
    journal = "Phys. Rev. D",
    volume = "78",
    pages = "074033",
    year = "2008"
}

@article{Hirono:2025dhz,
    author = "Hirono, Yuji and Kamada, Kohei and Yamamoto, Naoki and Yokokura, Ryo",
    title = "{Self-Similar Inverse Cascade from Generalized Symmetries}",
    eprint = "2501.07781",
    archivePrefix = "arXiv",
    primaryClass = "hep-th",
    doi = "10.1103/hyfx-91gm",
    journal = "Phys. Rev. Lett.",
    volume = "136",
    number = "6",
    pages = "061604",
    year = "2026"
}

@article{Co:2019jts,
    author = "Co, Raymond T. and Hall, Lawrence J. and Harigaya, Keisuke",
    title = "{Axion Kinetic Misalignment Mechanism}",
    eprint = "1910.14152",
    archivePrefix = "arXiv",
    primaryClass = "hep-ph",
    reportNumber = "LCTP-19-28",
    doi = "10.1103/PhysRevLett.124.251802",
    journal = "Phys. Rev. Lett.",
    volume = "124",
    number = "25",
    pages = "251802",
    year = "2020"
}

@ARTICLE{1957ApJ...126..457C,
       author = {{Chandrasekhar}, S. and {Kendall}, P.~C.},
        title = "{On Force-Free Magnetic Fields.}",
      journal = {Astrophysical Journal},
         year = 1957,
        month = sep,
       volume = {126},
        pages = {457},
          doi = {10.1086/146413},
       adsurl = {https://ui.adsabs.harvard.edu/abs/1957ApJ...126..457C}
}

@article{Domcke:2020quw,
    author = "Domcke, Valerie and Kamada, Kohei and Mukaida, Kyohei and Schmitz, Kai and Yamada, Masaki",
    title = "{Wash-In Leptogenesis}",
    eprint = "2011.09347",
    archivePrefix = "arXiv",
    primaryClass = "hep-ph",
    reportNumber = "CERN-TH-2020-196, RESCEU-22/20, DESY-20-202, TU-1112",
    doi = "10.1103/PhysRevLett.126.201802",
    journal = "Phys. Rev. Lett.",
    volume = "126",
    number = "20",
    pages = "201802",
    year = "2021"
}

@article{Campbell:1992jd,
    author = "Campbell, Bruce A. and Davidson, Sacha and Ellis, John R. and Olive, Keith A.",
    title = "{On the baryon, lepton flavor and right-handed electron asymmetries of the universe}",
    eprint = "hep-ph/9302221",
    archivePrefix = "arXiv",
    reportNumber = "CERN-TH-6642-92, ALBERTA-THY-30-92, UMN-TH-1112-92",
    doi = "10.1016/0370-2693(92)91079-O",
    journal = "Phys. Lett. B",
    volume = "297",
    pages = "118--124",
    year = "1992"
}

@article{Buchmuller:2001sr,
    author = "Buchmuller, W. and Plumacher, M.",
    title = "{Spectator processes and baryogenesis}",
    eprint = "hep-ph/0104189",
    archivePrefix = "arXiv",
    reportNumber = "DESY-01-046, OUTP-01-19-P",
    doi = "10.1016/S0370-2693(01)00614-1",
    journal = "Phys. Lett. B",
    volume = "511",
    pages = "74--76",
    year = "2001"
}

@article{Ranada:1989wc,
    author = "Ranada, A. F.",
    title = "{A Topological Theory of the Electromagnetic Field}",
    doi = "10.1007/BF00401864",
    journal = "Lett. Math. Phys.",
    volume = "18",
    pages = "97--106",
    year = "1989"
}

@article{Kamada:2022Chiral,
    author        = "Kamada, Kohei and Yamamoto, Naoki
                     and Yang, Di-Lun",
    title         = "{Chiral effects in astrophysics
                     and cosmology}",
    journal       = "Prog. Part. Nucl. Phys.",
    volume        = "129",
    pages         = "104016",
    year          = "2023",
    doi           = "10.1016/j.ppnp.2022.104016",
    eprint        = "2207.09184",
    archivePrefix = "arXiv",
    primaryClass  = "astro-ph.CO"
}

@article{Xia:2016any,
    author = "Xia, Xiao-liang and Qin, Hong and Wang, Qun",
    title = "{Approach to Chandrasekhar-Kendall-Woltjer State in a Chiral Plasma}",
    eprint = "1607.01126",
    archivePrefix = "arXiv",
    primaryClass = "nucl-th",
    doi = "10.1103/PhysRevD.94.054042",
    journal = "Phys. Rev. D",
    volume = "94",
    number = "5",
    pages = "054042",
    year = "2016"
}

@article{Peccei:1977hh,
    author = "Peccei, R. D. and Quinn, Helen R.",
    title = "{CP Conservation in the Presence of Instantons}",
    reportNumber = "ITP-568-STANFORD",
    doi = "10.1103/PhysRevLett.38.1440",
    journal = "Phys. Rev. Lett.",
    volume = "38",
    pages = "1440--1443",
    year = "1977"
}

@article{Weinberg:1977ma,
    author = "Weinberg, Steven",
    title = "{A New Light Boson?}",
    reportNumber = "HUTP-77/A074",
    doi = "10.1103/PhysRevLett.40.223",
    journal = "Phys. Rev. Lett.",
    volume = "40",
    pages = "223--226",
    year = "1978"
}

@article{Wilczek:1977pj,
    author = "Wilczek, Frank",
    title = "{Problem of Strong  $P$  and  $T$  Invariance in the Presence of Instantons}",
    reportNumber = "Print-77-0939 (COLUMBIA)",
    doi = "10.1103/PhysRevLett.40.279",
    journal = "Phys. Rev. Lett.",
    volume = "40",
    pages = "279--282",
    year = "1978"
}

@article{Marsh:2015xka,
    author = "Marsh, David J. E.",
    title = "{Axion Cosmology}",
    eprint = "1510.07633",
    archivePrefix = "arXiv",
    primaryClass = "astro-ph.CO",
    reportNumber = "KCL-PH-TH-2015-50",
    doi = "10.1016/j.physrep.2016.06.005",
    journal = "Phys. Rept.",
    volume = "643",
    pages = "1--79",
    year = "2016"
}

@article{Svrcek:2006yi,
    author = "Svrcek, Peter and Witten, Edward",
    title = "{Axions In String Theory}",
    eprint = "hep-th/0605206",
    archivePrefix = "arXiv",
    reportNumber = "SLAC-PUB-11894",
    doi = "10.1088/1126-6708/2006/06/051",
    journal = "JHEP",
    volume = "06",
    pages = "051",
    year = "2006"
}

@article{Arvanitaki:2009fg,
    author = "Arvanitaki, Asimina and Dimopoulos, Savas and Dubovsky, Sergei and Kaloper, Nemanja and March-Russell, John",
    title = "{String Axiverse}",
    eprint = "0905.4720",
    archivePrefix = "arXiv",
    primaryClass = "hep-th",
    doi = "10.1103/PhysRevD.81.123530",
    journal = "Phys. Rev. D",
    volume = "81",
    pages = "123530",
    year = "2010"
}

@article{Wilczek:1987mv,
    author = "Wilczek, Frank",
    title = "{Two Applications of Axion Electrodynamics}",
    reportNumber = "NSF-ITP-86-147",
    doi = "10.1103/PhysRevLett.58.1799",
    journal = "Phys. Rev. Lett.",
    volume = "58",
    pages = "1799",
    year = "1987"
}

@article{Qiu:2025bbi,
    author = "Qiu, Jian-Xiang and others",
    title = "{Observation of the axion quasiparticle in 2D MnBi$_{2}$Te$_{4}$}",
    eprint = "2504.12572",
    archivePrefix = "arXiv",
    primaryClass = "cond-mat.mes-hall",
    doi = "10.1038/s41586-025-08862-x",
    journal = "Nature",
    volume = "641",
    number = "8061",
    pages = "62--69",
    year = "2025"
}

@article{Qi:2008ew,
    author = "Qi, Xiao-Liang and Hughes, Taylor and Zhang, Shou-Cheng",
    title = "{Topological Field Theory of Time-Reversal Invariant Insulators}",
    eprint = "0802.3537",
    archivePrefix = "arXiv",
    primaryClass = "cond-mat.mes-hall",
    doi = "10.1103/PhysRevB.78.195424",
    journal = "Phys. Rev. B",
    volume = "78",
    pages = "195424",
    year = "2008"
}

@article{Sikivie:1983ip,
    author = "Sikivie, P.",
    editor = "Srednicki, M. A.",
    title = "{Experimental Tests of the Invisible Axion}",
    reportNumber = "PRINT-83-0597 (FLORIDA), UF-TP-83-13",
    doi = "10.1103/PhysRevLett.51.1415",
    journal = "Phys. Rev. Lett.",
    volume = "51",
    pages = "1415--1417",
    year = "1983",
    note = "[Erratum: Phys.Rev.Lett. 52, 695 (1984)]"
}

@article{Raffelt:1987im,
    author = "Raffelt, Georg and Stodolsky, Leo",
    title = "{Mixing of the Photon with Low Mass Particles}",
    reportNumber = "MPI-PAE/PTh-54/87",
    doi = "10.1103/PhysRevD.37.1237",
    journal = "Phys. Rev. D",
    volume = "37",
    pages = "1237",
    year = "1988"
}

@article{Carroll:1989vb,
    author = "Carroll, Sean M. and Field, George B. and Jackiw, Roman",
    title = "{Limits on a Lorentz and Parity Violating Modification of Electrodynamics}",
    reportNumber = "MIT-CTP-1782",
    doi = "10.1103/PhysRevD.41.1231",
    journal = "Phys. Rev. D",
    volume = "41",
    pages = "1231",
    year = "1990"
}

@article{Lue:1998mq,
    author = "Lue, Arthur and Wang, Li-Min and Kamionkowski, Marc",
    title = "{Cosmological signature of new parity violating interactions}",
    eprint = "astro-ph/9812088",
    archivePrefix = "arXiv",
    reportNumber = "CU-TP-926, CAL-675",
    doi = "10.1103/PhysRevLett.83.1506",
    journal = "Phys. Rev. Lett.",
    volume = "83",
    pages = "1506--1509",
    year = "1999"
}

@article{Fujita:2020ecn,
    author = "Fujita, Tomohiro and Murai, Kai and Nakatsuka, Hiromasa and Tsujikawa, Shinji",
    title = "{Detection of isotropic cosmic birefringence and its implications for axionlike particles including dark energy}",
    eprint = "2011.11894",
    archivePrefix = "arXiv",
    primaryClass = "astro-ph.CO",
    doi = "10.1103/PhysRevD.103.043509",
    journal = "Phys. Rev. D",
    volume = "103",
    number = "4",
    pages = "043509",
    year = "2021"
}

@article{Turner:1987bw,
    author = "Turner, Michael S. and Widrow, Lawrence M.",
    title = "{Inflation Produced, Large Scale Magnetic Fields}",
    reportNumber = "FERMILAB-PUB-87-154-A",
    doi = "10.1103/PhysRevD.37.2743",
    journal = "Phys. Rev. D",
    volume = "37",
    pages = "2743",
    year = "1988"
}

@article{Garretson:1992vt,
    author = "Garretson, W. Daniel and Field, George B. and Carroll, Sean M.",
    title = "{Primordial magnetic fields from pseudoGoldstone bosons}",
    eprint = "hep-ph/9209238",
    archivePrefix = "arXiv",
    reportNumber = "PRINT-92-0448 (CFA,CAMBRIDGE), CFA-3507",
    doi = "10.1103/PhysRevD.46.5346",
    journal = "Phys. Rev. D",
    volume = "46",
    pages = "5346--5351",
    year = "1992"
}

@article{Anber:2006xt,
    author = "Anber, Mohamed M. and Sorbo, Lorenzo",
    title = "{N-flationary magnetic fields}",
    eprint = "astro-ph/0606534",
    archivePrefix = "arXiv",
    doi = "10.1088/1475-7516/2006/10/018",
    journal = "JCAP",
    volume = "10",
    pages = "018",
    year = "2006"
}

@article{Choi:2016kke,
    author = "Choi, Kiwoon and Kim, Hyungjin and Sekiguchi, Toyokazu",
    title = "{Dynamics of the cosmological relaxation after reheating}",
    eprint = "1611.08569",
    archivePrefix = "arXiv",
    primaryClass = "hep-ph",
    reportNumber = "CTPU-16-33",
    doi = "10.1103/PhysRevD.95.075008",
    journal = "Phys. Rev. D",
    volume = "95",
    number = "7",
    pages = "075008",
    year = "2017"
}

@article{Agrawal:2017eqm,
    author = "Agrawal, Prateek and Marques-Tavares, Gustavo and Xue, Wei",
    title = "{Opening up the QCD axion window}",
    eprint = "1708.05008",
    archivePrefix = "arXiv",
    primaryClass = "hep-ph",
    doi = "10.1007/JHEP03(2018)049",
    journal = "JHEP",
    volume = "03",
    pages = "049",
    year = "2018"
}

@article{Kitajima:2017peg,
    author = "Kitajima, Naoya and Sekiguchi, Toyokazu and Takahashi, Fuminobu",
    title = "{Cosmological abundance of the QCD axion coupled to hidden photons}",
    eprint = "1711.06590",
    archivePrefix = "arXiv",
    primaryClass = "hep-ph",
    reportNumber = "RESCEU-11-17, TU-1052, IPMU-17-0160",
    doi = "10.1016/j.physletb.2018.04.024",
    journal = "Phys. Lett. B",
    volume = "781",
    pages = "684--687",
    year = "2018"
}

@ARTICLE{2010NatPh...6..284L,
       author = {{Li}, Rundong and {Wang}, Jing and {Qi}, Xiao-Liang and {Zhang}, Shou-Cheng},
        title = "{Dynamical axion field in topological magnetic insulators}",
      journal = {Nature Physics},
         year = 2010,
        month = apr,
       volume = {6},
       number = {4},
        pages = {284-288},
          doi = {10.1038/nphys1534},
archivePrefix = {arXiv},
       eprint = {0908.1537},
 primaryClass = {cond-mat.other},
       adsurl = {https://scixplorer.org/abs/2010NatPh...6..284L}
}

@article{Ooguri:2011aa,
    author = "Ooguri, Hirosi and Oshikawa, Masaki",
    title = "{Instability in magnetic materials with dynamical axion field}",
    eprint = "1112.1414",
    archivePrefix = "arXiv",
    primaryClass = "cond-mat.mes-hall",
    reportNumber = "CALT-68-2848, IPMU11-0173",
    doi = "10.1103/PhysRevLett.108.161803",
    journal = "Phys. Rev. Lett.",
    volume = "108",
    pages = "161803",
    year = "2012"
}

@article{Yamamoto:2023uzq,
    author = "Yamamoto, Naoki and Yokokura, Ryo",
    title = "{Generalized chiral instabilities, linking numbers, and non-invertible symmetries}",
    eprint = "2305.01234",
    archivePrefix = "arXiv",
    primaryClass = "hep-th",
    doi = "10.1007/JHEP07(2023)045",
    journal = "JHEP",
    volume = "07",
    pages = "045",
    year = "2023"
}

@ARTICLE{1998PhRvL..81.3503A,
       author = {{Alekseev}, Anton Yu. and {Cheianov}, Vadim V. and {Fr{\"o}hlich}, J{\"u}rg},
        title = "{Universality of Transport Properties in Equilibrium, the Goldstone Theorem, and Chiral Anomaly}",
      journal = {Phys. Rev. Lett.},
         year = 1998,
        month = oct,
       volume = {81},
       number = {16},
        pages = {3503-3506},
          doi = {10.1103/PhysRevLett.81.3503},
archivePrefix = {arXiv},
       eprint = {cond-mat/9803346},
 primaryClass = {cond-mat.mes-hall},
       adsurl = {https://scixplorer.org/abs/1998PhRvL..81.3503A}
}

@article{Joyce:1997uy,
    author = "Joyce, M. and Shaposhnikov, Mikhail E.",
    title = "{Primordial magnetic fields, right-handed electrons, and the Abelian anomaly}",
    eprint = "astro-ph/9703005",
    archivePrefix = "arXiv",
    reportNumber = "CERN-TH-97-31",
    doi = "10.1103/PhysRevLett.79.1193",
    journal = "Phys. Rev. Lett.",
    volume = "79",
    pages = "1193--1196",
    year = "1997"
}

@article{Akamatsu:2013pjd,
    author = "Akamatsu, Yukinao and Yamamoto, Naoki",
    title = "{Chiral Plasma Instabilities}",
    eprint = "1302.2125",
    archivePrefix = "arXiv",
    primaryClass = "nucl-th",
    reportNumber = "YITP-13-9",
    doi = "10.1103/PhysRevLett.111.052002",
    journal = "Phys. Rev. Lett.",
    volume = "111",
    pages = "052002",
    year = "2013"
}

@article{Boyarsky:2011uy,
    author = "Boyarsky, Alexey and Frohlich, Jurg and Ruchayskiy, Oleg",
    title = "{Self-consistent evolution of magnetic fields and chiral asymmetry in the early Universe}",
    eprint = "1109.3350",
    archivePrefix = "arXiv",
    primaryClass = "astro-ph.CO",
    reportNumber = "CERN-PH-TH-2011-231",
    doi = "10.1103/PhysRevLett.108.031301",
    journal = "Phys. Rev. Lett.",
    volume = "108",
    pages = "031301",
    year = "2012"
}

@article{Schober:2017cdw,
    author = {Schober, Jennifer and Rogachevskii, Igor and Brandenburg, Axel and Boyarsky, Alexey and Fr{\"o}hlich, J{\"u}rg and Ruchayskiy, Oleg and Kleeorin, Nathan},
    title = "{Laminar and turbulent dynamos in chiral magnetohydrodynamics. II. Simulations}",
    eprint = "1711.09733",
    archivePrefix = "arXiv",
    primaryClass = "physics.flu-dyn",
    reportNumber = "NORDITA-2017-118",
    doi = "10.3847/1538-4357/aaba75",
    journal = "Astrophys. J.",
    volume = "858",
    number = "2",
    pages = "124",
    year = "2018"
}

@article{Masada:2018swb,
    author = "Masada, Youhei and Kotake, Kei and Takiwaki, Tomoya and Yamamoto, Naoki",
    title = "{Chiral magnetohydrodynamic turbulence in core-collapse supernovae}",
    eprint = "1805.10419",
    archivePrefix = "arXiv",
    primaryClass = "astro-ph.HE",
    doi = "10.1103/PhysRevD.98.083018",
    journal = "Phys. Rev. D",
    volume = "98",
    number = "8",
    pages = "083018",
    year = "2018"
}

@article{Domcke:2018eki,
    author = "Domcke, Valerie and Mukaida, Kyohei",
    title = "{Gauge Field and Fermion Production during Axion Inflation}",
    eprint = "1806.08769",
    archivePrefix = "arXiv",
    primaryClass = "hep-ph",
    reportNumber = "DESY 18-098, DESY-18-098",
    doi = "10.1088/1475-7516/2018/11/020",
    journal = "JCAP",
    volume = "11",
    pages = "020",
    year = "2018"
}

@article{Cohen:1987vi,
    author = "Cohen, Andrew G. and Kaplan, David B.",
    title = "{Thermodynamic Generation of the Baryon Asymmetry}",
    reportNumber = "HUTP-87/A061",
    doi = "10.1016/0370-2693(87)91369-4",
    journal = "Phys. Lett. B",
    volume = "199",
    pages = "251--258",
    year = "1987"
}

@article{Co:2020jtv,
    author = "Co, Raymond T. and Fernandez, Nicolas and Ghalsasi, Akshay and Hall, Lawrence J. and Harigaya, Keisuke",
    title = "{Lepto-Axiogenesis}",
    eprint = "2006.05687",
    archivePrefix = "arXiv",
    primaryClass = "hep-ph",
    doi = "10.1007/JHEP03(2021)017",
    journal = "JHEP",
    volume = "03",
    pages = "017",
    year = "2021"
}

@article{Co:2019wyp,
    author = "Co, Raymond T. and Harigaya, Keisuke",
    title = "{Axiogenesis}",
    eprint = "1910.02080",
    archivePrefix = "arXiv",
    primaryClass = "hep-ph",
    reportNumber = "LCTP-19-27",
    doi = "10.1103/PhysRevLett.124.111602",
    journal = "Phys. Rev. Lett.",
    volume = "124",
    number = "11",
    pages = "111602",
    year = "2020"
}

@article{Co:2022kul,
    author = "Co, Raymond T. and Domcke, Valerie and Harigaya, Keisuke",
    title = "{Baryogenesis from decaying magnetic helicity in axiogenesis}",
    eprint = "2211.12517",
    archivePrefix = "arXiv",
    primaryClass = "hep-ph",
    reportNumber = "UMN--TH--4206/22, FTPI--MINN--22/36, CERN-TH-2022-199",
    doi = "10.1007/JHEP07(2023)179",
    journal = "JHEP",
    volume = "07",
    pages = "179",
    year = "2023"
}

@article{Affleck:1984fy,
    author = "Affleck, Ian and Dine, Michael",
    title = "{A New Mechanism for Baryogenesis}",
    reportNumber = "Print-84-0574 (PRINCETON)",
    doi = "10.1016/0550-3213(85)90021-5",
    journal = "Nucl. Phys. B",
    volume = "249",
    pages = "361--380",
    year = "1985"
}

@article{Dine:1995kz,
    author = "Dine, Michael and Randall, Lisa and Thomas, Scott D.",
    title = "{Baryogenesis from flat directions of the supersymmetric standard model}",
    eprint = "hep-ph/9507453",
    archivePrefix = "arXiv",
    reportNumber = "SLAC-PUB-6846, SLAC-PUB-95-6846, MIT-CTP-2441, SCIPP-95-20",
    doi = "10.1016/0550-3213(95)00538-2",
    journal = "Nucl. Phys. B",
    volume = "458",
    pages = "291--326",
    year = "1996"
}

@article{Giovannini:1997gp,
    author = "Giovannini, Massimo and Shaposhnikov, M. E.",
    title = "{Primordial magnetic fields, anomalous isocurvature fluctuations and big bang nucleosynthesis}",
    eprint = "hep-ph/9708303",
    archivePrefix = "arXiv",
    reportNumber = "CERN-TH-97-138",
    doi = "10.1103/PhysRevLett.80.22",
    journal = "Phys. Rev. Lett.",
    volume = "80",
    pages = "22--25",
    year = "1998"
}

@article{Giovannini:1997eg,
    author = "Giovannini, Massimo and Shaposhnikov, M. E.",
    title = "{Primordial hypermagnetic fields and triangle anomaly}",
    eprint = "hep-ph/9710234",
    archivePrefix = "arXiv",
    reportNumber = "CERN-TH-97-264, DAMTP-97-108",
    doi = "10.1103/PhysRevD.57.2186",
    journal = "Phys. Rev. D",
    volume = "57",
    pages = "2186--2206",
    year = "1998"
}

@article{Fujita:2016igl,
    author = "Fujita, Tomohiro and Kamada, Kohei",
    title = "{Large-scale magnetic fields can explain the baryon asymmetry of the Universe}",
    eprint = "1602.02109",
    archivePrefix = "arXiv",
    primaryClass = "hep-ph",
    doi = "10.1103/PhysRevD.93.083520",
    journal = "Phys. Rev. D",
    volume = "93",
    number = "8",
    pages = "083520",
    year = "2016"
}

@article{Kamada:2016eeb,
    author = "Kamada, Kohei and Long, Andrew J.",
    title = "{Baryogenesis from decaying magnetic helicity}",
    eprint = "1606.08891",
    archivePrefix = "arXiv",
    primaryClass = "astro-ph.CO",
    doi = "10.1103/PhysRevD.94.063501",
    journal = "Phys. Rev. D",
    volume = "94",
    number = "6",
    pages = "063501",
    year = "2016"
}

@article{Kamada:2016cnb,
    author = "Kamada, Kohei and Long, Andrew J.",
    title = "{Evolution of the Baryon Asymmetry through the Electroweak Crossover in the Presence of a Helical Magnetic Field}",
    eprint = "1610.03074",
    archivePrefix = "arXiv",
    primaryClass = "hep-ph",
    doi = "10.1103/PhysRevD.94.123509",
    journal = "Phys. Rev. D",
    volume = "94",
    number = "12",
    pages = "123509",
    year = "2016"
}

@article{Boyle:2001du,
    author = "Boyle, Latham A. and Caldwell, Robert R. and Kamionkowski, Marc",
    title = "{Spintessence! New models for dark matter and dark energy}",
    eprint = "astro-ph/0105318",
    archivePrefix = "arXiv",
    doi = "10.1016/S0370-2693(02)02590-X",
    journal = "Phys. Lett. B",
    volume = "545",
    pages = "17--22",
    year = "2002"
}

@article{Turner:1983he,
    author = "Turner, Michael S.",
    title = "{Coherent Scalar Field Oscillations in an Expanding Universe}",
    reportNumber = "EFI-83-29-CHICAGO",
    doi = "10.1103/PhysRevD.28.1243",
    journal = "Phys. Rev. D",
    volume = "28",
    pages = "1243",
    year = "1983"
}

@article{Brandenburg:2023rul,
    author = "Brandenburg, Axel and Kamada, Kohei and Schober, Jennifer",
    title = "{Decay law of magnetic turbulence with helicity balanced by chiral fermions}",
    eprint = "2302.00512",
    archivePrefix = "arXiv",
    primaryClass = "physics.plasm-ph",
    reportNumber = "NORDITA-2023-001, RESCEU-1/23",
    doi = "10.1103/PhysRevResearch.5.L022028",
    journal = "Phys. Rev. Res.",
    volume = "5",
    number = "2",
    pages = "L022028",
    year = "2023"
}

@article{Brandenburg:2023aco,
    author = "Brandenburg, Axel and Kamada, Kohei and Mukaida, Kyohei and Schmitz, Kai and Schober, Jennifer",
    title = "{Chiral magnetohydrodynamics with zero total chirality}",
    eprint = "2304.06612",
    archivePrefix = "arXiv",
    primaryClass = "hep-ph",
    reportNumber = "NORDITA-2023-014, RESCEU-5/23, KEK-TH-2504, MS-TP-23-13",
    doi = "10.1103/PhysRevD.108.063529",
    journal = "Phys. Rev. D",
    volume = "108",
    number = "6",
    pages = "063529",
    year = "2023"
}

@article{Domcke:2019mnd,
    author = "Domcke, Valerie and von Harling, Benedict and Morgante, Enrico and Mukaida, Kyohei",
    title = "{Baryogenesis from axion inflation}",
    eprint = "1905.13318",
    archivePrefix = "arXiv",
    primaryClass = "hep-ph",
    reportNumber = "DESY 19-084, DESY-19-084",
    doi = "10.1088/1475-7516/2019/10/032",
    journal = "JCAP",
    volume = "10",
    pages = "032",
    year = "2019"
}

@article{Brandenburg:1996fc,
    author = "Brandenburg, Axel and Enqvist, Kari and Olesen, Poul",
    title = "{Large scale magnetic fields from hydromagnetic turbulence in the very early universe}",
    eprint = "astro-ph/9602031",
    archivePrefix = "arXiv",
    reportNumber = "NORDITA-96-6-A",
    doi = "10.1103/PhysRevD.54.1291",
    journal = "Phys. Rev. D",
    volume = "54",
    pages = "1291--1300",
    year = "1996"
}

@article{Wang:2012bgb,
    author = "Wang, Zhong and Zhang, Shou-Cheng",
    title = "{Chiral anomaly, charge density waves, and axion strings from Weyl semimetals}",
    eprint = "1207.5234",
    archivePrefix = "arXiv",
    primaryClass = "cond-mat.str-el",
    doi = "10.1103/PhysRevB.87.161107",
    journal = "Phys. Rev. B",
    volume = "87",
    number = "16",
    pages = "161107",
    year = "2013"
}

@article{Cortijo:2016wnf,
    author = "Cortijo, Alberto and Kharzeev, Dmitri and Landsteiner, Karl and Vozmediano, Mar{\'\i}a A. H.",
    title = "{Strain induced Chiral Magnetic Effect in Weyl semimetals}",
    eprint = "1607.03491",
    archivePrefix = "arXiv",
    primaryClass = "cond-mat.mes-hall",
    doi = "10.1103/PhysRevB.94.241405",
    journal = "Phys. Rev. B",
    volume = "94",
    number = "24",
    pages = "241405",
    year = "2016"
}

@article{Amitani:2022pmu,
    author = "Amitani, Tatsuya and Nishida, Yusuke",
    title = "{Dynamical chiral magnetic current and instability in Weyl semimetals}",
    eprint = "2207.14272",
    archivePrefix = "arXiv",
    primaryClass = "cond-mat.mes-hall",
    doi = "10.1103/PhysRevB.107.014302",
    journal = "Phys. Rev. B",
    volume = "107",
    number = "1",
    pages = "014302",
    year = "2023"
}

\end{document}